\ifdefined\ANONYMOUS
\documentclass[acmsmall,screen,review,anonymous]{acmart}
\else
\documentclass[acmsmall,screen]{acmart}
\fi
\usepackage{booktabs}
\usepackage{array}
\usepackage{newunicodechar}
\newunicodechar{→}{\ensuremath{\to}}
\newunicodechar{−}{\ensuremath{-}}
\newunicodechar{ρ}{\ensuremath{\rho}}
\newunicodechar{≈}{\ensuremath{\approx}}

\setcopyright{none}
\acmJournal{TOIS}
\acmYear{2027}
\renewcommand\footnotetextcopyrightpermission[1]{}

\ifdefined\ANONYMOUS
\newcommand{\codeurl}{\url{https://anonymous.4open.science/r/register-hubness-7FF8}}
\else
\newcommand{\codeurl}{\url{https://github.com/fpachet/register-hubness-code}}
\fi
\begin{document}

\title{Casual Queries, Formal Documents: Register Mismatch and Query-Centred Hubs in Dense Retrieval}

\author{François Pachet}
\affiliation{%
  \institution{LIP6, Sorbonne Université, CNRS}
  \city{Paris}
  \country{France}}
\affiliation{%
  \institution{ImagineAllThePeople}
  \city{Paris}
  \country{France}}
\email{pachet@gmail.com}

\begin{abstract}
Dense retrievers increasingly search formal text written by language models, while people search in their own casual words. Asked whether to keep a Parmesan rind, a person answers ``Save it!'' and an LLM-written index ``It is recommended to save it'': the same answer in two registers. We measure what this register mismatch does to retrieval. We rewrite four collections (SciFact, NFCorpus, FiQA, LoTTE) into an expository and a personal register with content held fixed, and retrieve with eleven embedding models. Casual queries against formal documents lower nDCG@10, the quality of the top ten results, in 40 of 44 collection--model pairs, and concentrate results on a few hub documents in 36; the reverse mismatch does neither. The hubs lie closest to the centre of the queries, not of the corpus as the standard account predicts, in all 44 pairs. Real queries pay too: on LoTTE, forum questions lose more than search queries on the same answers in all 11 models, up to 119k answers, and in 32 of 44 pairs in four other domains. Hubness reduction removes hubs but not the cost; rewriting the query into the documents' register removes both.

\end{abstract}

\ccsdesc[500]{Information systems~Retrieval models and ranking}
\keywords{dense retrieval, hubness, register, query--document mismatch, LLM-generated index}

\maketitle

\section{Introduction}\label{introduction}

Someone types into a cooking site's search box: ``Should I use my Parmesan rind for cooking, or just toss it?'' A person who knows might answer ``Save it! Besides minestrone and other soups, I also use it to flavor sauces.'' An index written by a language model holds the same answer as ``It is recommended to save it. In addition to minestrone and other soups, it also works well for flavoring sauces.'' The two answers carry the same information; what separates them is register, a characteristic way of being written: who speaks, about whom, how formally \cite{biber2019register}. The question is written in the register of the first answer, and the index in that of the second. All three sentences come from our rewritten LoTTE collection (§\ref{experimental-design}), and every embedding model we test places the two registers in measurably different regions of its space.

Such pairs are becoming the norm, because people increasingly search text that no person wrote. Dense retrieval indexes abstracts and summaries, generated profiles and product descriptions, synthetic queries attached to documents \cite{nogueira2019doc2query} and hypothetical answers attached to queries \cite{gao2023hyde}. Retrieval-augmented systems go further and rewrite whole collections into chunks, summaries or propositions before indexing them. A generation prompt fixes the register of that text, usually formal and impersonal, and it is rarely evaluated as a retrieval parameter. The people who search the index write as they speak, often in the first person. We met the consequence in an application that matches people's own writing to 4,319 literary characters described in a critic's register: one minor character appeared in 30 \% of all result lists.

Such a document is a hub. In high-dimensional nearest-neighbour search, a few points appear in the neighbour lists of many others, first observed as songs recommended conspicuously often \cite{aucouturier2004sky,aucouturier2008scalefree,berenzweig2007anchors}. Hubs push relevant items out of result lists and make different users see the same results. The standard account places them near the centre of the data being searched \cite{radovanovic2010hubs}, and the usual corrections rescale each item's similarities by its neighbourhood in the data \cite{schnitzer2012scaling,conneau2018csls}. Cross-modal retrieval has shown that a gap between the regions of queries and of items creates hubs of its own \cite{liang2022modalitygap,bogolin2022qbnorm}. We show that a gap of the same kind arises inside one modality, between two ways of writing, and that it moves the hubs: under a register gap, the documents that become hubs are those closest to the centroid of the queries, not of the corpus.

To separate register from content, we rewrite four retrieval collections with a language model into an expository and a personal version, keeping the content fixed, and retrieve in every combination of query and document register with eleven embedding models from 22M to 560M parameters. Casual queries against formal documents lose effectiveness in 40 of 44 collection--model pairs, by 0.01--0.02 nDCG@10 (the standard score of the first ten results, from 0 to 1) for most models and 0.04 for both e5 models, and become hubbier in 36; the reverse mismatch does not. Our personal rewrites are more casual than real queries: real forum questions sit about halfway between their two rewrites. Yet real queries pay a cost too. On LoTTE, which pairs forum questions and search queries over the same human-written answers, the forum questions of the lifestyle domain lose more when the answers are rewritten formally, in all 11 models, and in all six models we tested at every collection size up to 119k answers; and within real queries the loss grows with how personal the query is. In four other LoTTE domains, forum questions still lose more in 32 of 44 model--domain pairs (sign test $p = 0.004$), but by a fifth to a half as much, and least in the domains where they are least casual relative to the search queries; the rise in hubness that real forum questions cause on lifestyle does not carry over to them. Two billion-parameter LLM-based embedders, gte-Qwen2-1.5B and Qwen3-Embedding-4B, are almost insensitive to our rewritten queries, yet their real forum questions still lose more than their search queries.

The remedies follow from the mechanism. A first-order model of the scores explains why the hubs move towards the queries: under a register gap, every document receives a query-independent bonus that grows with its closeness to the query centroid. Hubness reduction removes hubs best when calibrated on queries in the users' register, because only such queries estimate that bonus, and at best leaves effectiveness unchanged. Moving the query into the documents' register removes both the hubs and the cost, and a single LLM call that sees only the user's query does as well as an oracle rewrite in the 24 pairs where we tested it.

Our contributions:

\begin{enumerate}
\def\labelenumi{\arabic{enumi}.}
\item
  Evidence that casual queries against formal documents lower effectiveness and raise hubness, while the reverse mismatch does not: across 44 collection--model pairs, with sign tests and a mixed-effects model that accounts for shared models and collections; with real queries, on the same answers, in five domains (smaller outside the strongest one), at collection sizes up to 119k, with a dose--response within real queries; and for BM25. With a second rewriting LLM, whose personal register is milder, the cost holds for some model families but not all, and two LLM-based embedders of 1.5B and 4B parameters show it mainly with real queries.
\item
  A predictor of which documents become hubs: closeness to the centroid of the queries, which beats closeness to the centroid of the corpus in all 44 pairs, and a first-order account of why.
\item
  A comparison of remedies: hubness reduction, from CSLS to mutual proximity and Sinkhorn normalisation, must be calibrated on enough queries in the users' register and from the same collection, and does not restore effectiveness, whereas rewriting the query restores both. Re-ranking and lexical hybrids help only in some settings.
\item
  A controlled design that isolates register, with rewrites from two LLMs and fidelity checked by LLM judges from two vendors, an entailment model and a human rater.
\item
  The rewritten collections (four collections in two registers by two LLMs, the 119k LoTTE answers in the expository register, and four further LoTTE domains in two registers), prompts and code, at \codeurl.
\end{enumerate}

Section~\ref{related-work} presents related work, §\ref{experimental-design} the design, §\ref{the-phenomenon} the phenomenon, §\ref{real-queries} real queries, §\ref{mechanism} the mechanism, §\ref{remedies} remedies, §\ref{case-study-matching-people-to-literary-characters} the case study, §\ref{discussion} a discussion, and §\ref{limitations-and-conclusion} limitations and conclusions. Appendix~\ref{app:grid} lists every pair and Appendix~\ref{app:prompts} the prompts.

\section{Related work}\label{related-work}

\textbf{Hubness.} Radovanović et al.~\cite{radovanovic2010hubs} showed that hubs arise in high dimensions because points near the data mean are close to many others; the skewness of the k-occurrence distribution grows with intrinsic dimensionality. Corrections rescale similarities locally or globally: mutual proximity and local scaling \cite{schnitzer2012scaling}, globally corrected retrieval \cite{dinu2015hubness}, cross-domain similarity local scaling (CSLS) \cite{conneau2018csls}, and the inverted softmax \cite{smith2017invsoftmax}. Feldbauer and Flexer \cite{feldbauer2019comparison} compare them on fifty datasets. In text, hubness reduction improves sentence-embedding spaces \cite{nielsen2024hubness}. These accounts place the hubs near the centre of the data being searched; we find that, under a register gap, the relevant centre is that of the queries, and we give a first-order account of why.

\textbf{Cross-modal hubness.} Image--text retrieval suffers from hubs that are close to many captions \cite{bogolin2022qbnorm,chowdhury2024nnn}. Querybank normalisation \cite{bogolin2022qbnorm} and nearest-neighbour normalisation \cite{chowdhury2024nnn} correct each candidate with its similarity to a bank of reference queries, which is the role CSLS plays in our experiments; later methods balance the scores with Sinkhorn iterations over a query bank and a gallery bank \cite{wang2023balance,pan2025dbsn}. All of them estimate hubness from a bank of queries, and our results show that the register, size and origin of that bank matter. Contrastive image--text models leave the two modalities in separate regions, the modality gap \cite{liang2022modalitygap}, and reducing that gap linearly can concentrate predictions rather than spread them \cite{sato2026modalitygap}. We show a gap of the same kind inside one modality, between two ways of writing.

\textbf{Register and style.} Register is the variety of language associated with a situation of use: who writes to whom, for what purpose, through which channel \cite{biber1988variation,biber2019register}. Its linguistic markers, such as first-person pronouns, contractions, hedges and discourse markers, are the features we use to profile our rewrites (§\ref{experimental-design}). In retrieval, style has been studied mostly on the document side. Neural retrievers rank LLM-generated text above human-written text with the same content \cite{dai2024sourcebias}, and embedding models disfavour informal, emotive documents \cite{cao2025style}. We study the style of the query and its match with the style of the index, and find that the direction of the mismatch matters.

\textbf{Query--document style gap.} Short informal queries and formal documents differ in style as well as content. HyDE \cite{gao2023hyde} writes a hypothetical document before embedding the query, Query2doc \cite{wang2023query2doc} expands the query with generated text, and doc2query \cite{nogueira2019doc2query} adds predicted queries to documents; hypothetical prompt embeddings \cite{vake2025hype} index generated questions in place of the chunks, which moves the index towards the users' side at indexing time. How a generated expansion is combined with the query vector also matters \cite{sun2026anchorqe}. These methods are evaluated as recall improvements; we evaluate them as remedies for a register gap, with a control that separates their register effect from their general effect.

\textbf{Query variation and robustness.} The same information need can be expressed in many ways, and effectiveness varies with the formulation \cite{bailey2016uqv100}. Retrieval pipelines are sensitive to generated query variations \cite{penha2022variation} and to typos \cite{zhuang2021typos}. These studies perturb the query and measure the loss; we vary the register of both queries and documents, which shows that the loss depends on the match rather than on the query alone. LoTTE, released with ColBERTv2 \cite{santhanam2022colbertv2}, pairs two kinds of real queries, forum questions and search-engine queries \cite{khashabi2021gooaq}, over the same answers. We use it to test our predictions with queries written by people rather than by a model.

\textbf{Fairness between users.} When effectiveness depends on how a user writes, the cost is not spread evenly across users \cite{ekstrand2022fairness}. Our results identify one such dependence: users who write casually, in the first person, lose more against a formal index, and the hubs they see are the same documents for everyone.

\section{Experimental design}\label{experimental-design}

We hold content fixed, vary only the register of queries and documents, and compare all four combinations. We write the conditions as query register → document register: E→E, P→P, E→P and P→E, with E expository and P personal.

\textbf{Collections.} Four public collections with relevance judgements (Table~\ref{tab:collections}). For FiQA we keep every document relevant to a test query plus random others up to 3,000, and 1,500 queries including all test queries. For LoTTE we use the lifestyle domain (§\ref{four-other-domains} adds four others) and sample 500 forum and 500 search queries, keep up to three relevant answers per query plus 1,000 random answers, cut answers to their first 300 words, and mark a random 60 \% of the queries as test queries (615). The collections are small enough to rewrite every document twice with two LLMs and to embed every version with every model; §\ref{at-the-size-of-a-real-collection} tests the effect on a whole collection of 119k answers.

\begin{table}[tb]
\caption{Collections. Queries in parentheses: test queries used for nDCG.}
\label{tab:collections}
\small
\begin{tabular}{@{}llrr@{}}
\toprule
Collection & Queries $\to$ documents & Docs & Queries\\
\midrule
SciFact \cite{wadden2020scifact} & scientific claims $\to$ abstracts & 5,147 & 1,102 (300)\\
NFCorpus \cite{boteva2016nfcorpus} & lay page titles $\to$ medical abstracts & 3,619 & 1,498 (323)\\
FiQA \cite{maia2018fiqa} & forum questions $\to$ forum answers & 2,987 & 1,500 (648)\\
LoTTE lifestyle \cite{santhanam2022colbertv2} & forum questions and search queries $\to$ StackExchange answers & 3,152 & 1,000 (615)\\
\bottomrule
\end{tabular}
\end{table}

\textbf{Registers.} An LLM (Claude Haiku 5.5) rewrites each text twice in one request (Appendix~\ref{app:prompts}): \emph{expository} (third person, neutral and impersonal, as in an encyclopedia entry or an abstract) and \emph{personal} (first person singular, everyday spoken style, as in a message or forum post). The instruction keeps every fact, number, name and qualification, adds nothing, and keeps length within 20 \%. Queries stay queries in both versions. Rewriting both versions in one request keeps them parallel: the model sees the same text and produces the two registers side by side. Of 20,079 requests, 73 (0.36 \%) returned no usable output; those items are excluded from every condition. The original texts are kept as a third version. Haiku runs at its default temperature (1.0), the second rewriter (§\ref{a-second-rewriting-llm}) at 0.3. Below, \emph{casual} and \emph{formal} refer to these personal and expository registers.

The personal rewrites differ from the expository ones in more than grammatical person (Table~\ref{tab:features}). Per 100 words, personal documents contain 1.7--4.2 first-person singular pronouns (expository: 0.05--0.06), 1.0--3.9 contractions (0.1--0.6), 1.0--2.3 discourse markers such as \emph{just}, \emph{really} or \emph{actually} (0.1--0.6) and 0.5--1.0 hedges such as \emph{maybe} or \emph{I think} (0.05--0.19); personal queries contain 5.5--12.4 first-person pronouns per 100 words. These are the markers that separate interactive, informal registers from informational ones in corpus studies of register variation \cite{biber1988variation}.

\begin{table}[tb]
\caption{Linguistic profile of the Haiku rewrites, expository / personal: mean words, and per 100 words first-person singular pronouns, contractions, discourse markers and hedges. Source: \texttt{register\_features.json}.}
\label{tab:features}
\small
\begin{tabular}{@{}llccccc@{}}
\toprule
Collection & Texts & Words & 1st person sg. & Contractions & Discourse markers & Hedges\\
\midrule
SciFact & docs & 221 / 211 & 0.06 / 1.92 & 0.14 / 1.04 & 0.14 / 1.21 & 0.05 / 0.46\\
 & queries & 13 / 17 & 0.04 / 5.51 & 0.16 / 2.50 & 0.07 / 1.60 & 0.00 / 0.21\\
NFCorpus & docs & 240 / 223 & 0.05 / 1.66 & 0.18 / 1.00 & 0.12 / 1.01 & 0.06 / 0.48\\
 & queries & 6 / 8 & 0.01 / 12.35 & 0.40 / 3.39 & 0.08 / 2.08 & 0.01 / 0.44\\
FiQA & docs & 154 / 151 & 0.05 / 4.23 & 0.64 / 3.93 & 0.48 / 2.14 & 0.19 / 1.02\\
 & queries & 12 / 14 & 0.01 / 10.83 & 0.43 / 2.39 & 0.05 / 1.30 & 0.05 / 0.17\\
LoTTE & docs & 138 / 135 & 0.05 / 3.85 & 0.39 / 3.74 & 0.57 / 2.29 & 0.18 / 0.89\\
 & queries & 10 / 12 & 0.01 / 10.97 & 0.12 / 3.31 & 0.13 / 1.06 & 0.00 / 0.14\\
\bottomrule
\end{tabular}
\end{table}

\textbf{Fidelity.} Three independent checks and a human check find changes of meaning rare, and as rare in personal as in expository rewrites (Table~\ref{tab:fidelity}). A blind check by a second LLM from the same vendor (Claude Sonnet 5.5) of 150 documents judged 95 \% of expository and 87 \% of personal rewrites fully faithful; one rewrite in 300 changed the content. A judge from another vendor (Mistral Large 3), shown each of the 1,881 test queries with its two rewrites in random order, found a change of meaning in 1.2 \% of expository and 1.2 \% of personal rewrites. Most other differences of the personal rewrites were added first-person framing (598 cases) rather than lost content (18 cases, against 42 for expository rewrites). A bidirectional entailment model (NLI cross-encoder, DeBERTa-v3-base) classifies 1.7 \% of expository and 2.4 \% of personal rewrites as contradicting the original.

One author rated 50 items drawn from the judged samples (15 documents and 35 queries, both rewrites of each, without seeing the judges' verdicts): no document rewrite and one query rewrite in 70 changed the content, and all 100 rewrites read in the intended register. A further 26 query rewrites lost or added a nuance, as often in expository (12) as in personal (14) rewrites, mostly SciFact claims turned into questions. On whether the content changed, the human agreed with Claude Sonnet on 30 of 30 document ratings and with Mistral Large on 68 of 70 query ratings.

Numbers of the original are kept in 92.5--99 \% of cases. Measured against the original, personal versions are 7--17 \% shorter (median ratio of length). Against the expository version, personal documents have 2--7 \% fewer words but personal queries 18--46 \% more, so length does not move with register in a single direction; the dose--response within real queries (§\ref{doseresponse-within-real-queries}), whose length we do not change, also points to register rather than length. Formulaic openings of personal rewrites (``I came across\ldots{}'', 37--55 \% in SciFact and NFCorpus) do not predict which documents become hubs.

\begin{table}[tb]
\caption{Fidelity of the rewrites, expository / personal. Sonnet: share of 50 documents per collection judged fully faithful. Mistral: share of test-query rewrites judged to change the content. NLI: share classified as contradicting the original. Source: \texttt{faithfulness.json}, \texttt{judge\_mistral.json}, \texttt{nli\_check.json}.}
\label{tab:fidelity}
\small
\begin{tabular}{@{}lcccc@{}}
\toprule
Collection & Sonnet, docs (\%) & Queries judged & Mistral changed (\%) & NLI contradiction (\%)\\
\midrule
SciFact & 100 / 88 & 296 & 1.4 / 2.7 & 6.1 / 3.4\\
NFCorpus & 100 / 94 & 322 & 4.7 / 3.4 & 1.2 / 2.2\\
FiQA & 86 / 80 & 648 & 0.2 / 0.2 & 0.8 / 1.1\\
LoTTE & -- & 615 & 0.3 / 0.3 & 0.8 / 3.3\\
\bottomrule
\end{tabular}
\end{table}

\textbf{Models.} Eight embedding models from eight families: multi\-lingual-e5-small \cite{wang2024me5}, bge-small-en-v1.5 \cite{xiao2023cpack}, gte-small \cite{li2023gte}, all-MiniLM-L6-v2 \cite{reimers2019sbert}, snowflake-arctic-embed-s \cite{merrick2024arctic}, jina-embeddings-v2-small-en \cite{gunther2023jina}, nomic-embed-text-v1.5 \cite{nussbaum2025nomic}, all as int8 ONNX with their recommended query and passage prefixes, and mistral-embed through its API. Three large models, bge-large-en-v1.5 \cite{xiao2023cpack}, mxbai-embed-large-v1 \cite{lee2024mxbai} and multilingual-e5-large \cite{wang2024me5}, run in float16 with sentence-transformers on a GPU, with the same prefixes. This gives eleven models from nine families. The base-size models of the first three families (e5, bge, gte) are evaluated on fixed 2,000-document subsamples of the BEIR collections. Inputs are truncated to 512 tokens.

\textbf{Measures.} For each query we take the 10 nearest documents by cosine similarity. Hubness is the skewness of the k-occurrence distribution N10 \cite{radovanovic2010hubs}, complemented by the share of result lists that contain the most-retrieved document. Queries are split at random into a reference half, used only for calibration and centroids, and an evaluation half on which hubness is measured. Effectiveness is nDCG@10 on the test queries. The register gap of a model on a collection is the length of the mean difference between the personal and expository embeddings of the same documents; its unit vector is the register direction.

\textbf{Statistics.} Each prediction is tested across the 44 collection--model pairs with a two-sided sign test. Because pairs share models and collections, we also fit a mixed-effects model to the pair-level differences, with crossed random intercepts for model and collection (REML), and refit it with the model family in place of the model. Within pairs we use a paired bootstrap over queries (1,000 resamples).

\section{The phenomenon}\label{the-phenomenon}

Casual queries against formal documents lower effectiveness in 40 of 44 pairs and raise hubness in 36 of 44 (Table~\ref{tab:predictions}). Each prediction is stated before the comparison and tested across the eleven models and four collections.

\begin{table}[tb]
\caption{Predictions, over 44 collection--model pairs (11 models $\times$ 4 collections), with two-sided sign tests.}
\label{tab:predictions}
\small
\begin{tabular}{@{}p{9.5cm}rl@{}}
\toprule
Prediction & Pairs & $p$\\
\midrule
nDCG@10 lower for P$\to$E than for E$\to$E & 40/44 & $2\times10^{-8}$\\
Skewness of $N_{10}$ higher for P$\to$E than for E$\to$E & 36/44 & $3\times10^{-5}$\\
Skewness higher for E$\to$P than for P$\to$P (reverse mismatch) & 13/44 & 0.01 (lower)\\
Skewness higher for P$\to$P than for E$\to$E (personal register) & 35/44 & $10^{-4}$\\
Hub counts follow closeness to the query centroid more than to the document centroid, in all four conditions & 44/44 & $10^{-13}$\\
CSLS calibrated on the query register removes more hubs than CSLS calibrated on the other register & 42/44 & $10^{-10}$\\
\bottomrule
\end{tabular}
\end{table}

The six predictions are a family; with Holm's correction all six remain significant (largest adjusted $p = 0.01$). The hubness result does not depend on the measure of hubness either. Against E$\to$E, P$\to$E raises the share of the most-retrieved document in 33 of 42 pairs with a difference, the share of all retrievals taken by the top 1~\% of documents in 35 of 39, and the share of documents that are never retrieved (anti-hubs) in 36 of 44 (all $p \le 3\times10^{-4}$). The reverse mismatch lowers the first two (13 of 39 higher, $p = 0.05$; 12 of 39, $p = 0.02$) and leaves anti-hubs unchanged (22 of 40).

Pairs share models and collections, so the sign tests treat dependent pairs as independent. The mixed-effects model gives the same picture (Table~\ref{tab:mixed}): P→E lowers nDCG@10 by 0.019 (95 \% CI 0.008--0.030, $p = 0.001$), multiplies skewness by 1.30 ($p = 0.02$) and favours the query centroid over the document centroid by 0.17 in $\rho$ ($p = 0.001$). With the model family instead of the model as random effect, the effectiveness and centroid results hold ($p \le 0.003$) and the hubness result weakens ($p = 0.06$). The mean over collections is negative for nDCG@10 in all 11 models and the skewness ratio above 1 in all 11. The reverse mismatch tends to lower skewness, but not significantly ($p = 0.10$).

\begin{table}[tb]
\caption{Mixed-effects estimates over the 44 pairs: crossed random intercepts for model and collection (REML). Family: the model family instead of the model as random effect. Last columns: model means and collection means with the sign of the estimate. Source: \texttt{mixed.json}.}
\label{tab:mixed}
\small
\begin{tabular}{@{}>{\raggedright\arraybackslash}p{5.2cm}rcccc c@{}}
\toprule
Outcome & Estimate & 95\,\% CI & $p$ & $p$ (fam.) & Models & Coll.\\
\midrule
nDCG@10(P$\to$E) $-$ nDCG@10(E$\to$E) & $-0.019$ & [-0.030, -0.007] & 0.0011 & 0.0032 & 11/11 & 4/4\\
log skewness ratio, P$\to$E / E$\to$E & $+0.264$ & [+0.037, +0.491] & 0.023 & 0.062 & 11/11 & 4/4\\
log skewness ratio, E$\to$P / P$\to$P (reverse) & $-0.160$ & [-0.348, +0.028] & 0.095 & 0.17 & 8/11 & 4/4\\
$\rho$(query centroid) $-$ $\rho$(document centroid), P$\to$E & $+0.168$ & [+0.067, +0.268] & 0.001 & 0.0012 & 11/11 & 4/4\\
\bottomrule
\end{tabular}
\end{table}

\subsection{Size of the effect}\label{size-of-the-effect}

\begin{figure}[tb]
\centering
\includegraphics[width=0.7\textwidth]{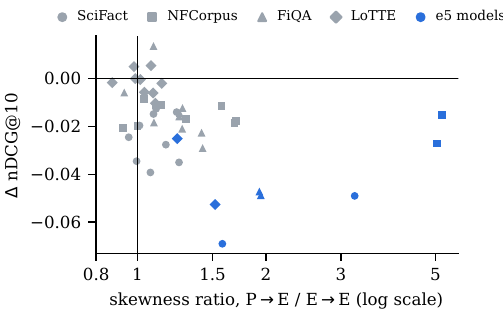}
\Description{Scatter plot of the 44 collection-model pairs: skewness ratio on the horizontal axis, change in nDCG@10 on the vertical axis; most points lie right of 1 and below 0, the e5 models furthest.}
\caption{Each of the 44 collection--model pairs: personal queries against expository documents compared with expository queries against the same documents. Most pairs lie right of 1 (more hubs) and below 0 (lower nDCG@10); the e5 models (blue: small and large) are the extreme.}
\label{fig:pairs}
\end{figure}

The effect differs across models (Table~\ref{tab:models}, Figure~\ref{fig:pairs}). It is largest for multilingual-e5-small: its median skewness ratio is 2.6 and it loses 0.041 nDCG@10 on average. At its extreme (NFCorpus, e5-small), one document appears in 35 \% of all top-10 lists of personal queries, against 8 \% for expository queries. The six other small open models lose 0.012--0.021 nDCG@10, with skewness ratios of 1.02--1.19. Mistral-embed, the only commercial model, has the smallest effectiveness cost (−0.001), although its hubness rises in all four collections. Appendix~\ref{app:grid} lists all four conditions for every pair.

\begin{table}[tb]
\caption{P$\to$E compared with E$\to$E, per model over the four collections. Gap: range of the register gap. Skew: median of P$\to$E\,/\,E$\to$E skewness. Hubbier, nDCG lower: collections out of four.}
\label{tab:models}
\small
\begin{tabular}{@{}lccccc@{}}
\toprule
Model & Gap & Skew & Hubbier & $\Delta$nDCG@10 & Lower\\
\midrule
e5-small & 0.15--0.23 & 2.59 & 4 & $-0.041$ & 4\\
jina-small & 0.11--0.15 & 1.02 & 2 & $-0.021$ & 4\\
MiniLM & 0.13--0.21 & 1.04 & 2 & $-0.020$ & 4\\
arctic-s & 0.14--0.15 & 1.15 & 4 & $-0.017$ & 4\\
bge-small & 0.15--0.18 & 1.19 & 3 & $-0.016$ & 4\\
gte-small & 0.07--0.10 & 1.17 & 3 & $-0.016$ & 4\\
nomic & 0.11--0.12 & 1.05 & 3 & $-0.012$ & 3\\
mistral-embed & 0.09--0.15 & 1.11 & 4 & $-0.001$ & 2\\
\midrule
e5-large & 0.16--0.25 & 1.76 & 4 & $-0.042$ & 4\\
bge-large & 0.17--0.20 & 1.17 & 4 & $-0.010$ & 4\\
mxbai-large & 0.17--0.21 & 1.11 & 3 & $-0.010$ & 3\\
\bottomrule
\end{tabular}
\end{table}

Paired bootstrap intervals (1,000 resamples of the queries, 43 of the 44 pairs) put the increase in skewness above zero in 18 pairs and below zero in none, and the drop in nDCG@10 below zero in 25 pairs and above zero in one. For the reverse mismatch (E→P against P→P), the interval of the skewness change lies below zero in 8 pairs and above it in 1. The intervals were computed from a second embedding of the collections; its point estimates have the same sign as those of the main runs in 38 of the 40 pairs of the local models, for both measures.

\textbf{Model size.} Larger models do not remove the effect. The three large models lose effectiveness in 11 of their 12 pairs and become hubbier in 11 of 12. Size halves the cost for bge (−0.016 small, −0.010 large) but not for e5: multilingual-e5-large loses 0.042 nDCG@10, as much as its small sibling, and on NFCorpus one document appears in 17 \% of the personal queries' result lists against 4 \% for expository queries. On 2,000-document subsamples, the base-size models of e5, bge and gte also lose effectiveness in 9 of 9 pairs and become hubbier in 8 of 9; e5-base loses 0.021--0.045 nDCG@10, bge-base and gte-base 0.006--0.017. Size is therefore no cure: whether the cost shrinks depends on the family.

\textbf{Cutoff.} The result does not depend on the cutoff (Table~\ref{tab:ksens}): over the 40 pairs of the ten local models, P→E is less effective than E→E in 39, 38 and 38 pairs at $k$ = 5, 10 and 20, and hubbier (skewness of $N_k$) in 32, 32 and 34. The median skewness ratio grows with $k$, from 1.09 to 1.24: the mismatch spreads the same few documents over longer result lists.

\begin{table}[tb]
\caption{Cutoff sensitivity over the 40 pairs of the ten local models: P$\to$E against E$\to$E with nDCG@$k$ and the skewness of $N_k$. Source: \texttt{review2.json}.}
\label{tab:ksens}
\small
\begin{tabular}{@{}ccccc@{}}
\toprule
$k$ & nDCG lower & Mean $\Delta$nDCG@$k$ & Hubbier & Median skew ratio\\
\midrule
5 & 39/40 & $-0.022$ & 32/40 & 1.09\\
10 & 38/40 & $-0.021$ & 32/40 & 1.20\\
20 & 38/40 & $-0.019$ & 34/40 & 1.24\\
\bottomrule
\end{tabular}
\end{table}

\subsection{The mismatch is directional}\label{the-mismatch-is-directional}

Expository queries against personal documents are not hubbier than the matched personal condition: E→P is hubbier than P→P in only 13 of 44 pairs. The personal register is somewhat hub-prone in itself (P→P is hubbier than E→E in 35 of 44 pairs), but the configuration that produces hubs is informal queries searching a formal index. That is the configuration of most systems that index text written by a model.

\subsection{A lexical retriever is affected too}\label{a-lexical-retriever-is-affected-too}

The effect is not specific to dense retrieval (Table~\ref{tab:bm25}). With a standard BM25 pipeline (BM25Okapi, $k_1 = 1.5$, $b = 0.75$, English stopwords removed, Snowball stemming), personal queries against expository documents lose 0.018--0.052 nDCG@10 in all four collections, about as much as the embedding models, and become hubbier in all four (NFCorpus: the most-retrieved document appears in 19 \% of result lists against 8 \%). Unlike with dense models, the reverse mismatch is also hubbier than P→P, in three collections.

\begin{table}[tb]
\caption{BM25 in the register grid. Standard: lower-cased word tokens, English stopwords, Snowball stemming; raw tokens: no stopword removal or stemming. Top: share (\%) of result lists that contain the most-retrieved document. Source: \texttt{bm25\_std.json}, \texttt{bm25.json}.}
\label{tab:bm25}
\small
\begin{tabular}{@{}llcccccccc@{}}
\toprule
& & \multicolumn{2}{c}{nDCG@10} & \multicolumn{2}{c}{Skewness} & \multicolumn{2}{c}{Top (\%)} & \multicolumn{2}{c}{Skewness} \\ \cmidrule(lr){3-4}\cmidrule(lr){5-6}\cmidrule(lr){7-8}\cmidrule(lr){9-10} Collection & Pipeline & E$\to$E & P$\to$E & E$\to$E & P$\to$E & E$\to$E & P$\to$E & P$\to$P & E$\to$P\\
\midrule
SciFact & standard & 0.705 & 0.653 & 1.43 & 2.94 & 2 & 5 & 1.72 & 1.57\\
 & raw tokens & 0.673 & 0.597 & 1.55 & 4.10 & 2 & 5 & 2.59 & 1.65\\
NFCorpus & standard & 0.328 & 0.296 & 8.61 & 15.09 & 8 & 19 & 4.81 & 8.05\\
 & raw tokens & 0.287 & 0.230 & 10.86 & 12.36 & 12 & 22 & 7.95 & 5.59\\
FiQA & standard & 0.487 & 0.462 & 1.86 & 3.02 & 3 & 6 & 1.57 & 2.13\\
 & raw tokens & 0.432 & 0.355 & 2.09 & 17.65 & 4 & 36 & 2.39 & 2.40\\
LoTTE & standard & 0.683 & 0.665 & 1.51 & 1.63 & 3 & 2 & 1.40 & 1.95\\
 & raw tokens & 0.620 & 0.550 & 1.97 & 16.46 & 3 & 30 & 2.15 & 2.07\\
\bottomrule
\end{tabular}
\end{table}

Without stopword removal or stemming, the cost doubles (0.057--0.077) and the hubs become extreme (FiQA: skewness 2.1 → 17.7; the top document appears in 36 \% of result lists against 4 \%), which shows where lexical hubs come from: the few formal documents that contain the queries' casual words. First-person pronouns, contraction pieces, discourse markers and hedges make up 10--18 \% of the tokens of personal queries; they carry 5--14 \% of the BM25 score of all top-10 matches but 24--44 \% of the score of matches with the 20 strongest hubs, led by \emph{I} and \emph{my}. Removing those words from the queries removes the hubs on FiQA and LoTTE (skewness 17.7 → 2.2 and 16.5 → 1.9) and recovers most of the loss there. A standard stopword list removes the pronouns but not the hedges and discourse markers, which is part of why some cost remains.

\textbf{Casual words in dense retrieval.} Dense models depend far less on these words (Table~\ref{tab:ablation}): removing them from the personal queries narrows the gap to expository queries only from 0.021 to 0.017 nDCG@10 on average (better in 29 of 40 pairs, still below expository queries in 35) and the skewness ratio from 1.20 to 1.09. The two e5 models gain the most (e5-small: from $-0.043$ to $-0.031$) but keep most of their cost. In dense retrieval the register lies mostly beyond the casual vocabulary, in the phrasing and framing of the whole query.

\begin{table}[tb]
\caption{Dense retrieval with the casual words removed from the personal queries (first-person pronouns, contraction pieces, discourse markers, hedges): mean over collections of the nDCG@10 change against expository queries, and median skewness ratio. P: personal queries; P$^-$: the same without casual words. Source: \texttt{review4.json}.}
\label{tab:ablation}
\small
\begin{tabular}{@{}lcccc@{}}
\toprule
Model & $\Delta$nDCG, P & $\Delta$nDCG, P$^-$ & Skew, P & Skew, P$^-$\\
\midrule
e5-small & $-0.043$ & $-0.031$ & 2.75 & 2.16\\
e5-large & $-0.042$ & $-0.028$ & 1.76 & 1.40\\
bge-small & $-0.012$ & $-0.011$ & 1.11 & 1.01\\
bge-large & $-0.010$ & $-0.009$ & 1.17 & 1.10\\
gte-small & $-0.015$ & $-0.013$ & 1.12 & 1.11\\
MiniLM & $-0.021$ & $-0.017$ & 1.06 & 1.08\\
arctic-s & $-0.021$ & $-0.018$ & 1.19 & 1.15\\
jina-small & $-0.019$ & $-0.021$ & 0.99 & 0.93\\
nomic & $-0.015$ & $-0.011$ & 1.13 & 1.03\\
mxbai-large & $-0.010$ & $-0.007$ & 1.11 & 1.07\\
\bottomrule
\end{tabular}
\end{table}

\subsection{A second rewriting LLM}\label{a-second-rewriting-llm}

To check that the effect is not a habit of one generator, Mistral Large 3 rewrote every document and query again with the same prompts (20,077 requests, 29 unparseable). Its personal register is milder: per 100 words, its personal queries contain 2.8--9.7 first-person pronouns, against 5.5--12.4 for Haiku's. Over the 40 pairs of the ten local models, three results hold (Table~\ref{tab:generator}).

\begin{table}[tb]
\caption{Second rewriting LLM. Mean over the four collections of the nDCG@10 change P$\to$E $-$ E$\to$E and median skewness ratio, with both texts rewritten by Claude Haiku 5.5 or both by Mistral Large 3; crossed: personal queries of one LLM against expository documents of the other, minus expository queries of the same LLM against the same documents. Source: \texttt{generator.json}.}
\label{tab:generator}
\small
\begin{tabular}{@{}lcccccc@{}}
\toprule
& \multicolumn{2}{c}{Haiku} & \multicolumn{2}{c}{Mistral} & \multicolumn{2}{c}{Crossed $\Delta$nDCG} \\ \cmidrule(lr){2-3}\cmidrule(lr){4-5}\cmidrule(lr){6-7} Model & $\Delta$nDCG & Skew & $\Delta$nDCG & Skew & P$_\text{H}\to$E$_\text{M}$ & P$_\text{M}\to$E$_\text{H}$\\
\midrule
e5-small & $-0.043$ & 2.75 & $-0.085$ & 2.02 & $-0.106$ & $-0.017$\\
e5-large & $-0.042$ & 1.75 & $-0.071$ & 1.55 & $-0.103$ & $-0.021$\\
bge-small & $-0.012$ & 1.10 & $-0.001$ & 0.91 & $-0.014$ & $-0.001$\\
bge-large & $-0.010$ & 1.18 & $+0.002$ & 0.92 & $-0.007$ & $+0.004$\\
gte-small & $-0.015$ & 1.12 & $-0.008$ & 1.03 & $-0.013$ & $-0.007$\\
MiniLM & $-0.021$ & 1.06 & $-0.012$ & 1.01 & $-0.014$ & $-0.012$\\
arctic-s & $-0.021$ & 1.19 & $-0.006$ & 1.01 & $-0.016$ & $-0.005$\\
jina-small & $-0.019$ & 0.99 & $-0.013$ & 1.00 & $-0.022$ & $-0.008$\\
nomic & $-0.015$ & 1.13 & $-0.002$ & 1.01 & $-0.012$ & $-0.005$\\
mxbai-large & $-0.010$ & 1.10 & $+0.001$ & 0.91 & $-0.006$ & $+0.002$\\
\bottomrule
\end{tabular}
\end{table}

Hubs follow the query centroid in all 40 pairs. The e5 models remain the extreme, with a larger cost than with Haiku's rewrites (e5-small $-0.085$, e5-large $-0.071$ nDCG@10; on FiQA one document appears in 21 \% of the personal queries' result lists against 7 \%). And Haiku's personal queries lose effectiveness against Mistral's expository documents in 38 of 40 pairs ($-0.031$ on average), so the cost does not come from queries and documents sharing a generator.

Other results weaken. With Mistral's own personal queries, P→E is less effective than E→E in only 26 of 40 pairs ($p = 0.08$) and hubbier in 24; bge, mxbai, arctic and nomic lose almost nothing ($-0.006$ to $+0.002$), and Mistral's personal queries against Haiku's expository documents lose only 0.007. The reverse mismatch is hubbier than P→P in 30 of 40 pairs, unlike with Haiku's rewrites.

\textbf{Result.} The second generator confirms the mechanism, with hubs at the query centroid in every pair, and shows that a shared generator does not create the cost. It does not confirm its breadth: with milder personal queries, a clear cost remains only for the e5, MiniLM and gte models. How much a model loses therefore depends on how casual the queries are, which is what the next section measures with real queries (§\ref{doseresponse-within-real-queries}).

\subsection{Billion-parameter LLM-based embedders}\label{a-billion-parameter-embedder}

The eleven models above are encoder models of at most 560M parameters. Recent embedders are built on decoder LLMs with billions of parameters and are trained with instructions. We ran two of them in float16, with their recommended retrieval instruction on the query side, on the same grid (Table~\ref{tab:billion}): gte-Qwen2-1.5B-instruct and Qwen3-Embedding-4B.

Both barely react to our rewrites. P→E loses 0.022 and 0.017 nDCG@10 against E→E on SciFact and essentially nothing on the other three collections ($-0.007$ and $-0.004$ on average). Their retrieval is almost free of hubs in every condition (skewness 1.5--2.7, against up to 33 for the smaller models under mismatch), although their register gaps (0.11--0.23) are comparable to those of the bge models. The mechanism is still visible. gte-Qwen2 is hubbier under P→E in all four collections, if mildly (NFCorpus: skewness 1.7 → 2.7, the most-retrieved document in 4.6 \% of result lists against 1.9 \%); Qwen3 in two. For both, hub counts follow closeness to the query centroid more than to the document centroid in all four conditions of all four collections. Bank-based corrections do not help them: CSLS costs up to 0.041 nDCG@10 (gte-Qwen2, SciFact).

Real queries tell a different story (§\ref{forum-questions-and-search-queries-on-the-same-answers}). On LoTTE, forum questions lose 0.028 (gte-Qwen2) and 0.029 (Qwen3) nDCG@10 when the answers are rewritten formally, against 0.010 and 0.004 for search queries, about the same difference as the mean of the eleven smaller models (0.024 against 0.004). In the four other LoTTE domains their forum questions lose more than their search queries in 6 of 8 cases (§\ref{four-other-domains}). The dose--response within real queries is weaker: the least, middle and most personal thirds of Qwen3's LoTTE queries lose 0.011, 0.016 and 0.024, as for the other models, but gte-Qwen2 shows no trend on LoTTE (0.023, 0.013, 0.019), and neither model on FiQA, where every third loses much more than with the smaller models (0.06--0.08). Large instruction-tuned embedders thus absorb the controlled register shift of our rewrites, but not the difference between real casual and real formal queries, which involves more than register.

\begin{table}[tb]
\caption{Billion-parameter LLM-based embedders in the register grid: nDCG@10 of E$\to$E and P$\to$E and their difference, skewness of $N_{10}$ in the four conditions, and Spearman $\rho$ of hub counts with closeness to the query / document centroid (P$\to$E). Source: \texttt{results\_<model>.json}.}
\label{tab:billion}
\small
\begin{tabular}{@{}llcccccccc@{}}
\toprule
& & \multicolumn{3}{c}{nDCG@10} & \multicolumn{4}{c}{Skewness of $N_{10}$} & \\ \cmidrule(lr){3-5}\cmidrule(lr){6-9} Model & Collection & E$\to$E & P$\to$E & $\Delta$ & E$\to$E & P$\to$E & P$\to$P & E$\to$P & $\rho$ query / doc\\
\midrule
gte-Qwen2-1.5B & SciFact & 0.779 & 0.757 & $-0.022$ & 1.56 & 1.66 & 1.73 & 1.78 & 0.23 / 0.18\\
 & NFCorpus & 0.387 & 0.384 & $-0.003$ & 1.66 & 2.69 & 1.91 & 1.55 & 0.29 / -0.05\\
 & FiQA & 0.706 & 0.704 & $-0.002$ & 1.64 & 1.86 & 1.61 & 1.83 & 0.57 / 0.40\\
 & LoTTE & 0.868 & 0.868 & $-0.001$ & 1.57 & 1.60 & 1.54 & 1.74 & 0.21 / 0.11\\
\addlinespace[2pt]
Qwen3-Emb-4B & SciFact & 0.780 & 0.762 & $-0.017$ & 1.53 & 1.55 & 1.68 & 1.64 & 0.17 / 0.13\\
 & NFCorpus & 0.411 & 0.409 & $-0.003$ & 1.87 & 1.79 & 1.81 & 1.79 & 0.27 / 0.08\\
 & FiQA & 0.736 & 0.739 & $+0.003$ & 1.70 & 1.92 & 1.61 & 1.60 & 0.50 / 0.23\\
 & LoTTE & 0.876 & 0.876 & $0.000$ & 1.55 & 1.54 & 1.56 & 1.56 & 0.17 / 0.05\\
\bottomrule
\end{tabular}
\end{table}

\section{Real queries}\label{real-queries}

The controlled design uses queries rewritten by a model, which may be more personal than people's own. On LoTTE lifestyle, real queries confirm the effectiveness cost in every model, and the hubness effect in most; in four other LoTTE domains the cost appears in most models but is smaller, and the hubness effect does not (§\ref{four-other-domains}).

\subsection{Where real queries sit}\label{where-real-queries-sit}

We locate each real query between its own expository rewrite (0) and its personal rewrite (1), along the register direction of the documents. Real FiQA forum questions sit at a median of 0.32--0.42 depending on the model, LoTTE forum questions at 0.40--0.56, NFCorpus page titles at $-0.02$ to 0.17 and LoTTE search queries at −0.29 to 0.48 (0.24 or less for all models but e5-large). Our personal rewrites are therefore an upper bound on how casual queries are, and forum questions lie about halfway.

\subsection{Forum questions and search queries on the same answers}\label{forum-questions-and-search-queries-on-the-same-answers}

\begin{figure}[tb]
\centering
\includegraphics[width=0.7\textwidth]{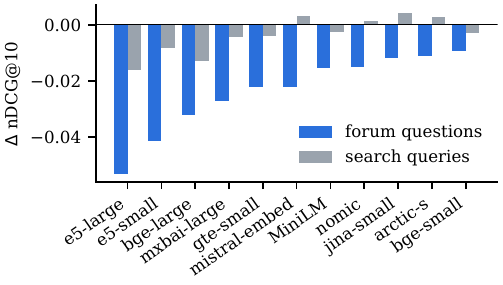}
\Description{Bar chart per model of the change in nDCG@10 of real LoTTE queries when the answers are rewritten formally; forum questions lose more than search queries for every model.}
\caption{For each model, the change in nDCG@10 of real LoTTE queries when the answers are rewritten in the expository register. Casual forum questions (blue) lose more than search queries (grey) in every model.}
\label{fig:lotte}
\end{figure}

LoTTE provides two kinds of real queries over the same human-written answers. We first use the lifestyle domain (§\ref{four-other-domains} adds four others) and run the original queries against the original answers and against their expository rewrite. If register drives the cost, the casual forum questions should lose more than the search queries. They do, in 11 of 11 models (Table~\ref{tab:lotte}, Figure~\ref{fig:lotte}): their nDCG@10 falls by 0.024 on average against 0.004 for search queries. Hubness rises for forum questions in 8 of 11 models (e5-small: skewness 2.5 → 9.3) and for search queries in 4 of 11. On FiQA, real forum questions against the expository rewrite of the answers score below the personal rewrite and the original answers in 4 of the 4 models tested (e5-small: 0.530 against 0.564 and 0.576).

\begin{table}[tb]
\caption{Real LoTTE queries against the original answers and against their expository rewrite: nDCG@10 change for forum questions and search queries, and skewness for forum questions. Source: \texttt{lotte\_natural.json}.}
\label{tab:lotte}
\small
\begin{tabular}{@{}lcccc@{}}
\toprule
Model & $\Delta$nDCG forum & $\Delta$nDCG search & Skew forum, orig. & Skew forum, expos.\\
\midrule
e5-small & $-0.042$ & $-0.008$ & 2.46 & 9.28\\
e5-large & $-0.053$ & $-0.016$ & 4.20 & 3.55\\
bge-small & $-0.009$ & $-0.003$ & 1.83 & 2.32\\
bge-large & $-0.032$ & $-0.013$ & 1.67 & 1.97\\
gte-small & $-0.022$ & $-0.004$ & 1.58 & 1.81\\
MiniLM & $-0.015$ & $-0.002$ & 1.50 & 1.55\\
arctic-s & $-0.011$ & $+0.003$ & 2.24 & 2.22\\
jina-small & $-0.012$ & $+0.004$ & 1.86 & 1.89\\
nomic & $-0.015$ & $+0.001$ & 1.81 & 1.89\\
mxbai-large & $-0.027$ & $-0.004$ & 1.56 & 1.72\\
mistral-embed & $-0.022$ & $+0.003$ & 2.95 & 2.80\\
\bottomrule
\end{tabular}
\end{table}

\subsection{Dose--response within real queries}\label{doseresponse-within-real-queries}

\begin{figure}[tb]
\centering
\includegraphics[width=0.7\textwidth]{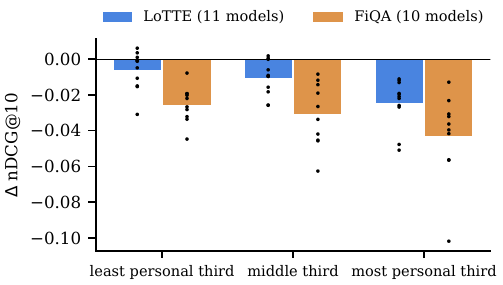}
\Description{Bar chart of the change in nDCG@10 by register tercile of real queries on LoTTE and FiQA; the most personal tercile loses the most.}
\caption{Change in nDCG@10 of real queries when the documents are rewritten in the expository register, by register tercile of the query (position between its expository and personal rewrites). Bars: mean over models; dots: individual models.}
\label{fig:dose}
\end{figure}

If register is the cause, the more personal a real query is, the more it should lose. For each test query of LoTTE and FiQA, we correlate its register position with its nDCG@10 loss on the expository rewrite. The correlation is negative in 19 of 21 model--collection pairs, though small (Spearman ρ down to −0.13, significant at 0.05 in 5). On LoTTE, averaged over models, the least personal third of queries loses 0.006, the middle third 0.011 and the most personal third 0.025; on FiQA, 0.025, 0.031 and 0.043 (Figure~\ref{fig:dose}). The most personal third loses the most in 18 of 21 pairs. The correlation is weak at the level of single queries, as expected when the loss of one query depends mostly on its few relevant documents; the trend appears once queries are grouped.

\subsection{Four other domains}\label{four-other-domains}

The tests above use one LoTTE domain, lifestyle. LoTTE has four others, writing, recreation, science and technology, each with forum questions and search queries over StackExchange answers. We sampled each exactly as lifestyle (500 forum and 500 search queries, up to three relevant answers per query plus 1,000 random answers, 300 words, 60 \% test queries), rewrote every answer and query with the same LLM and instruction (54 of 17,032 requests failed; US\$4.58 in batch), and repeated the forum-versus-search test and the dose--response with the eleven models and the two LLM-based embedders (Table~\ref{tab:domains}; every model in Appendix~\ref{app:domains}).

The direction holds in every domain, but the size does not. Forum questions lose more than search queries in 32 of the 44 new model--domain pairs (sign test $p = 0.004$), against 11 of 11 on lifestyle, and their extra loss averages 0.004 nDCG@10 on writing, 0.005 on science, 0.006 on technology and 0.011 on recreation, against 0.020 on lifestyle. Lifestyle is therefore the strongest of the five domains, not a typical one. The models that were most sensitive on lifestyle remain so: mistral-embed and e5-large show the extra loss in all four domains (e5-large: forum questions lose 0.044 on technology against 0.022 for search queries). The two LLM-based embedders show it in 6 of 8 domain--model cases (not Qwen3 on writing, nor gte-Qwen2 on science), by up to 0.023 (gte-Qwen2, recreation).

\begin{figure}[tb]
\centering
\includegraphics[width=0.7\textwidth]{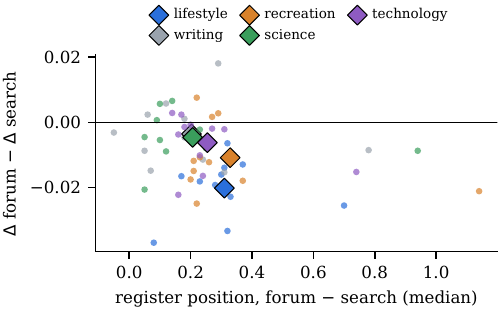}
\Description{Scatter plot over five LoTTE domains and eleven models: the difference between the register positions of forum and search queries against the extra nDCG@10 loss of forum questions; domains whose forum questions are more casual relative to their search queries show a larger extra loss.}
\caption{Five LoTTE domains, eleven models. Horizontal: median register position of forum questions minus that of search queries. Vertical: nDCG@10 change of forum questions minus that of search queries when the answers are rewritten expository. Dots: models; diamonds: domain means.}
\label{fig:domains}
\end{figure}

The domains differ in how casual their forum questions are. Relative to their own rewrites, forum questions sit at a median position of 0.40--0.47 on lifestyle, recreation and technology, but at 0.22--0.23 on writing and science, closer to the search queries. The gap between the positions of forum and search queries orders the domains by their extra loss (Figure~\ref{fig:domains}): Spearman $\rho = -0.90$ over the five domains, a descriptive figure with five points, and $\rho = -0.31$ ($p = 0.02$) over the 55 model--domain pairs. This is what the register account predicts: the forum-versus-search contrast is a test of register only to the extent that the two kinds of queries differ in register.

The dose--response within real queries also carries over, more weakly. The correlation between a query's register position and its loss is negative in 32 of 44 pairs (significant at 0.05 in 10), and the most personal third of queries loses most in 28 of 44; averaged over models, the least and most personal thirds lose 0.000 and 0.016 on science, 0.006 and 0.018 on recreation, 0.009 and 0.020 on technology, but writing shows no trend (0.000, 0.007, 0.005). The hubness effect of real queries, by contrast, does not carry over: the skewness of forum questions rises in only 21 of 44 pairs, and that of search queries in 20. With rewritten queries, the controlled comparison holds in three domains (P→E below E→E in 10, 10 and 9 of 11 models on writing, science and technology) but not on recreation (4 of 11).

\textbf{Result.} The cost of real casual queries is not specific to lifestyle: in every domain forum questions lose more than search queries in most models, and the extra loss is largest where they are most casual. Its size on lifestyle is, however, the top of the range: elsewhere it is a fifth to a half as large, and the rise in hubness seen with real lifestyle queries does not generalise.

\begin{table}[tb]
\caption{Real LoTTE queries in five domains (lifestyle as in Table~\ref{tab:lotte}), eleven models: median register position of forum / search queries (0 = their expository rewrite, 1 = their personal rewrite), mean nDCG@10 change of forum and search queries when the answers are rewritten expository and its difference, models in which forum questions lose more and in which their skewness rises, models with a negative dose--response correlation, mean loss of the least / middle / most personal third of queries, and the same forum-vs-search test for the two LLM-based embedders. Source: \texttt{lotte\_domains.json}, \texttt{lotte\_natural.json}, \texttt{dose.json}.}
\label{tab:domains}
\scriptsize\setlength{\tabcolsep}{3pt}
\begin{tabular}{@{}lccccccccc@{}}
\toprule
Domain & Position F / S & $\Delta$ forum & $\Delta$ search & Diff. & F loses more & Skew F rises & $\rho<0$ & Loss by third & LLM emb.\\
\midrule
Lifestyle & 0.47 / 0.18 & $-0.024$ & $-0.004$ & $-0.020$ & 11/11 & 8/11 & 11/11 & $-0.006$ / $-0.011$ / $-0.024$ & 2/2\\
Writing & 0.23 / 0.12 & $-0.006$ & $-0.002$ & $-0.004$ & 7/11 & 4/11 & 8/11 & $0.000$ / $-0.007$ / $-0.005$ & 1/2\\
Recreation & 0.44 / 0.21 & $-0.016$ & $-0.005$ & $-0.011$ & 8/11 & 6/11 & 9/11 & $-0.006$ / $-0.006$ / $-0.018$ & 2/2\\
Science & 0.22 / 0.08 & $-0.008$ & $-0.004$ & $-0.005$ & 8/11 & 6/11 & 8/11 & $0.000$ / $-0.001$ / $-0.016$ & 1/2\\
Technology & 0.40 / 0.17 & $-0.016$ & $-0.010$ & $-0.006$ & 9/11 & 5/11 & 7/11 & $-0.009$ / $-0.009$ / $-0.020$ & 2/2\\
\bottomrule
\end{tabular}
\end{table}

\subsection{At the size of a real collection}\label{at-the-size-of-a-real-collection}

The collections above hold at most a few thousand documents. Hubness grows with the number of points~\cite{radovanovic2010hubs}, so the effect could grow with the collection, or be drowned among many more competing documents. We therefore ran the 1,000 LoTTE queries against the whole test collection: 119,365 answers, each rewritten by the same LLM with the same instruction restricted to the expository version (96 of 119,461 requests failed; US\$28 in batch). Nested subsets of about 3k (the answers of §\ref{forum-questions-and-search-queries-on-the-same-answers}), 10k and 30k answers give the curve in between. Every answer judged relevant counts here, instead of at most three per query, so absolute scores differ from §\ref{forum-questions-and-search-queries-on-the-same-answers}. Six models cover the three families with small and large sizes (Table~\ref{tab:scale}).

\begin{figure}[tb]
\centering
\includegraphics[width=0.85\textwidth]{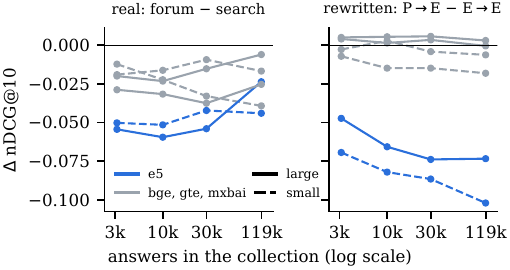}
\Description{Two line charts against LoTTE collection size, up to 119k answers: the extra nDCG@10 loss of forum questions over search queries, and of personal over expository rewrites, one line per model.}
\caption{LoTTE, nested subsets up to the whole collection (119k answers, rewritten expository). Left: nDCG@10 loss of real forum questions minus that of real search queries. Right: personal minus expository rewrites of the same queries. Blue: e5; solid: large models.}
\label{fig:scale}
\end{figure}

The test with real queries holds at every size (Figure~\ref{fig:scale}, left): forum questions lose more than search queries in all 24 model--size cells. On the whole collection the extra loss is 0.044 nDCG@10 for e5-small, 0.039 for bge-small, 0.024 for e5-large, 0.025 for bge-large, 0.017 for gte and 0.006 for mxbai.

With rewritten queries, the families part (Figure~\ref{fig:scale}, right). For e5, the cost of personal queries grows with size: from 0.069 to 0.102 nDCG@10 for e5-small and from 0.047 to 0.073 for e5-large; on the whole collection these queries are still hubbier (skewness 11.8 against 7.4 and 14.6 against 8.1; the ten most retrieved answers fill 2.0~\% against 1.2~\% and 2.3~\% against 1.3~\% of all result slots). For bge-small the cost grows from 0.007 to 0.018; for gte, bge-large and mxbai it stays within 0.006 of zero, and personal queries are not hubbier. Collection size therefore does not dilute the effect on real casual queries; the hub effect of rewritten queries at scale is specific to the e5 models.

\begin{table}[tb]
\caption{LoTTE at increasing collection size (nested subsets up to all 119,365 answers, rewritten expository). Real queries: nDCG@10 change of forum questions and search queries from the original to the expository answers, and their difference. Rewritten queries: P$\to$E $-$ E$\to$E, skewness and the share (\%) of result slots filled by the ten most-retrieved answers, P$\to$E / E$\to$E. Source: \texttt{lotte\_scale.json}.}
\label{tab:scale}
\footnotesize
\begin{tabular}{@{}lrcccccc@{}}
\toprule
& & \multicolumn{3}{c}{Real queries, $\Delta$nDCG@10} & \multicolumn{3}{c}{Rewritten queries} \\ \cmidrule(lr){3-5}\cmidrule(lr){6-8} Model & Answers & Forum & Search & Difference & $\Delta$nDCG@10 & Skewness & Top-10 slots (\%)\\
\midrule
e5-small & 3,148 & $-0.078$ & $-0.028$ & $-0.050$ & $-0.069$ & 12.58 / 6.25 & 6.4 / 3.4\\
 & 9,987 & $-0.084$ & $-0.033$ & $-0.052$ & $-0.082$ & 9.49 / 4.47 & 4.7 / 2.1\\
 & 29,970 & $-0.079$ & $-0.037$ & $-0.042$ & $-0.087$ & 8.47 / 4.22 & 2.7 / 1.3\\
 & 119,365 & $-0.082$ & $-0.038$ & $-0.044$ & $-0.102$ & 11.77 / 7.44 & 2.0 / 1.2\\
\addlinespace[2pt]
bge-small & 3,148 & $-0.022$ & $-0.009$ & $-0.012$ & $-0.007$ & 1.62 / 1.62 & 2.1 / 2.0\\
 & 9,987 & $-0.022$ & $0.000$ & $-0.022$ & $-0.015$ & 2.56 / 2.44 & 1.5 / 1.4\\
 & 29,970 & $-0.041$ & $-0.008$ & $-0.033$ & $-0.015$ & 3.66 / 3.95 & 1.1 / 1.2\\
 & 119,365 & $-0.049$ & $-0.010$ & $-0.039$ & $-0.018$ & 6.62 / 7.38 & 1.0 / 1.2\\
\addlinespace[2pt]
gte-small & 3,148 & $-0.028$ & $-0.009$ & $-0.019$ & $-0.003$ & 1.41 / 1.50 & 1.8 / 2.0\\
 & 9,987 & $-0.024$ & $-0.008$ & $-0.016$ & $+0.003$ & 2.41 / 2.42 & 1.4 / 1.4\\
 & 29,970 & $-0.027$ & $-0.018$ & $-0.009$ & $-0.004$ & 3.86 / 3.90 & 1.2 / 1.2\\
 & 119,365 & $-0.035$ & $-0.019$ & $-0.017$ & $-0.006$ & 6.81 / 7.57 & 1.0 / 1.2\\
\addlinespace[2pt]
e5-large & 3,148 & $-0.094$ & $-0.040$ & $-0.054$ & $-0.047$ & 5.80 / 3.65 & 5.9 / 3.4\\
 & 9,987 & $-0.110$ & $-0.050$ & $-0.059$ & $-0.066$ & 13.49 / 4.53 & 6.1 / 2.6\\
 & 29,970 & $-0.119$ & $-0.065$ & $-0.054$ & $-0.074$ & 16.88 / 7.32 & 4.1 / 2.1\\
 & 119,365 & $-0.114$ & $-0.091$ & $-0.024$ & $-0.073$ & 14.60 / 8.13 & 2.3 / 1.3\\
\addlinespace[2pt]
bge-large & 3,148 & $-0.039$ & $-0.011$ & $-0.029$ & $+0.004$ & 1.94 / 1.89 & 2.4 / 2.3\\
 & 9,987 & $-0.040$ & $-0.009$ & $-0.032$ & $+0.002$ & 2.64 / 2.66 & 1.6 / 1.5\\
 & 29,970 & $-0.042$ & $-0.004$ & $-0.038$ & $+0.004$ & 3.89 / 3.90 & 1.2 / 1.2\\
 & 119,365 & $-0.035$ & $-0.009$ & $-0.025$ & $0.000$ & 7.03 / 7.26 & 1.1 / 1.1\\
\addlinespace[2pt]
mxbai-large & 3,148 & $-0.031$ & $-0.011$ & $-0.020$ & $+0.005$ & 1.70 / 1.60 & 2.2 / 2.1\\
 & 9,987 & $-0.030$ & $-0.007$ & $-0.023$ & $+0.006$ & 2.49 / 2.44 & 1.5 / 1.5\\
 & 29,970 & $-0.027$ & $-0.012$ & $-0.015$ & $+0.006$ & 3.80 / 3.90 & 1.2 / 1.2\\
 & 119,365 & $-0.019$ & $-0.013$ & $-0.006$ & $+0.003$ & 7.32 / 7.57 & 1.1 / 1.2\\
\bottomrule
\end{tabular}
\end{table}

\section{Mechanism}\label{mechanism}

Under a register gap, the hubs are the documents closest to where the queries are, not to where the documents are.

\subsection{Query-centred hubs}\label{query-centred-hubs}

The classical account of hubness says that points near the data mean are near everything \cite{radovanovic2010hubs}, which places the hubs near the centre of the corpus. For each pair and condition we correlate each document's hub count (its N10 on evaluation queries) with its cosine closeness to two centroids: that of the reference queries and that of the documents. The query centroid wins in all four conditions of all 44 pairs. For P→E, Spearman ρ with the query centroid has a median of 0.40 (0.17--0.64), against 0.21 (−0.12 to 0.51) with the document centroid. The 20 strongest hubs of each pair sit at a median 87th percentile of closeness to the query centroid. With matched registers the two centroids nearly coincide and both accounts agree. With a gap they separate, and the hubs follow the queries.

\subsection{A first-order account}\label{a-first-order-account}

A simple model of the scores explains why. Write each query as its mean plus a query-specific part, $q = \mu_Q + \varepsilon_q$ with $\mathbb{E}[\varepsilon_q] = 0$. The score of a document $d$ (unit vectors, cosine similarity) splits into two terms:
\begin{equation}
s(q,d) \;=\; \underbrace{\langle \mu_Q, d\rangle}_{b_d} \;+\; \langle \varepsilon_q, d\rangle .
\end{equation}
The first term is the same for every query: an offset $b_d$, the document's closeness to the query centroid. Only the second term depends on the query. Suppose the query-specific terms of different documents have comparable spread. Then the chance that $d$ enters a query's top $k$ rises with $b_d$, so the expected k-occurrence $N_k(d)$ increases with $b_d$, and the skewness of $N_k$ grows with the spread of $b_d$ across documents relative to the spread of the query-specific terms. Hubs are the documents with the largest offsets.

Now write the query centroid as the document centroid plus a gap, $\mu_Q = \mu_D + \Delta$. The offset becomes
\begin{equation}
b_d \;=\; \langle \mu_D, d\rangle \;+\; \langle \Delta, d\rangle, \qquad \operatorname{Var}_d\!\big(\langle \Delta, d\rangle\big) = \Delta^{\!\top} \Sigma_D\, \Delta ,
\end{equation}
where $\Sigma_D$ is the covariance of the documents. With matched registers, $\Delta \approx 0$ and the offset is closeness to the corpus centre: the classical account. A register gap adds the term $\langle \Delta, d\rangle$. Its variance across documents grows with the size of the gap and with how much the documents differ along it, and it moves the hubs from the corpus centroid towards the query centroid, which is what §\ref{query-centred-hubs} observes.

The account predicts three further observations.
\begin{enumerate}
\item \emph{The gap predicts hubness better than effectiveness} (§\ref{how-far-the-gap-predicts-the-cost}). The offset raises the same documents for every query, which is exactly what $N_k$ counts. Effectiveness falls only when a raised document displaces a relevant one, which depends on how close the relevant documents are to the boundary of the top $k$.
\item \emph{A correction must be calibrated on queries in the users' register} (§\ref{correcting-the-scores}). CSLS, querybank normalisation and mutual proximity subtract from each score an estimate of the document's offset, computed from its similarities to a bank of queries. With a bank in the users' register, the estimate approximates $\langle \mu_Q, d\rangle$. With a bank in the documents' register, it approximates $\langle \mu_D, d\rangle$ and leaves the gap term $\langle \Delta, d\rangle$ in place. A small bank estimates the offset with more noise, and a bank from another collection estimates the offset of the wrong queries.
\item \emph{Rewriting the query removes the cause} (§\ref{aligning-the-registers}). Moving the query into the documents' register sets $\Delta \approx 0$, which removes the extra offset without touching the query-specific term that carries relevance.
\end{enumerate}

The account is first-order. It treats the offset as global, whereas top-$k$ retrieval depends on the upper tail of each query's scores, where the local geometry around each query matters; it is therefore no surprise that projecting out one register direction removes only part of the effect (§\ref{the-register-direction}). It also does not explain by itself why the reverse mismatch adds no hubs. For E→P the gap is reversed and the offset favours the personal documents that lean towards the expository register; whether this creates hubs depends on how the two document registers spread along $\Delta$, and they need not spread alike.

\subsection{The register direction}\label{the-register-direction}

The difference between the personal and expository embeddings of the same documents is consistent enough to define a register direction for each model and collection. In the case study it separates held-out characters' third-person and first-person descriptions perfectly. For P→E, hub counts correlate with each document's projection on that direction, towards the query register, with a median ρ of 0.15 (−0.04 to 0.50). The hubs are partly the documents whose wording happens to lean towards the queries' register. Projecting the direction out of queries and documents reduces skewness in 37 of 44 pairs, but only slightly (§\ref{correcting-the-scores}): the register difference is not a single offset that a projection cancels. The register direction is estimated from pairs of documents, whereas the gap $\Delta$ of §\ref{a-first-order-account} separates queries from documents; the two need not coincide, which is another reason why the projection does little.

\subsection{How far the gap predicts the cost}\label{how-far-the-gap-predicts-the-cost}

\begin{figure}[tb]
\centering
\includegraphics[width=0.7\textwidth]{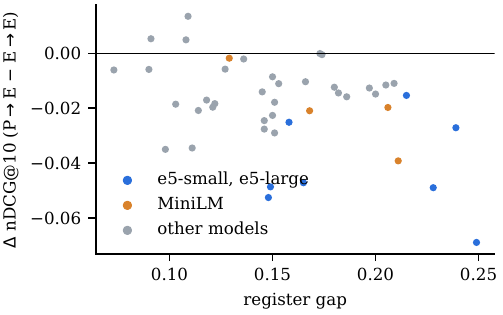}
\Description{Scatter plot of register gap against nDCG@10 cost for the 44 pairs; the e5 models have the largest gaps and costs.}
\caption{Register gap and nDCG@10 cost for each of the 44 collection--model pairs. The e5 models (blue: small and large) combine the largest gaps and costs; MiniLM (orange) shows that a large gap does not always bring a large cost.}
\label{fig:gap}
\end{figure}

Models differ in how strongly they separate the two registers. Across the 44 pairs, the register gap correlates with the hubness increase (Spearman ρ = 0.41, p = 0.006), but only weakly with the loss of effectiveness (ρ = −0.26, p = 0.09; Figure~\ref{fig:gap}), as the first-order account predicts. The relation is partial. The two e5 models have both the largest gaps and the largest costs, but MiniLM has gaps almost as large with an ordinary cost, the large bge and mxbai models have large gaps and small costs, and between the nine family means the relation is not significant. Within a family, size changes the cost without changing the gap: base and small models of e5, bge and gte have similar gaps. Adding the 18 pairs of the base and small models on 2,000-document subsamples strengthens the relation with hubness ($\rho = 0.46$, $p = 0.0001$, 62 pairs). The gap is a useful warning sign, not a law.

\section{Remedies}\label{remedies}

Moving the query into the documents' register fixes both hubness and effectiveness, and a cheap rewriter that sees only the user's query is enough. Hubness reduction fixes only hubness, and only when calibrated on the queries' register. We compare remedies on P→E, each against the uncorrected P→E retrieval of the same pair (Table~\ref{tab:remedies}).

\subsection{Correcting the scores}\label{correcting-the-scores}

CSLS \cite{conneau2018csls} lowers each document's similarity by the mean of its 10 highest similarities to reference queries, taken either in the personal register (that of the live queries) or in the expository register. Every bank-based correction uses the reference half of the queries as its bank (421, 608 and 433 queries on SciFact, NFCorpus and FiQA, fewer on LoTTE, where 60 \% of the queries are test queries), never the evaluation queries. Register removal projects the register direction out of queries and documents. We also test mutual proximity \cite{schnitzer2012scaling} (Gaussian, from the query's similarities to the documents and the document's similarities to the bank), Sinkhorn normalisation over the bank \cite{wang2023balance} (50 iterations), the inverted softmax \cite{smith2017invsoftmax} (both with inverse temperature 20, not tuned), PCA whitening, and a hybrid with BM25 (equal weights on per-query z-scores), each bank-based method with either bank.

\begin{table}[tb]
\caption{Remedies for personal queries against expository documents. Skew: median of corrected\,/\,uncorrected skewness (below 1: fewer hubs). Better: pairs where nDCG@10 improves.}
\label{tab:remedies}
\small
\begin{tabular}{@{}>{\raggedright\arraybackslash}p{7.5cm}cccc@{}}
\toprule
Remedy & Pairs & Skew & $\Delta$nDCG@10 & Better\\
\midrule
CSLS, query-register reference & 44 & 0.73 & $-0.012$ & 12\\
CSLS, other-register reference & 44 & 0.85 & $-0.025$ & 4\\
Register direction removed & 44 & 0.94 & $+0.005$ & 37\\
Upper bound: expository rewrite of the query & 44 & 0.88 & $+0.019$ & 40\\
Mean of personal and expository query vectors & 44 & 0.93 & $+0.020$ & 44\\
\midrule
\multicolumn{5}{@{}l}{\emph{40 pairs, without mistral-embed}}\\
Mutual proximity, query-register bank & 40 & 0.66 & $0.000$ & 21\\
Mutual proximity, other-register bank & 40 & 0.72 & $-0.007$ & 15\\
Sinkhorn, query-register bank & 40 & 0.65 & $-0.002$ & 16\\
Sinkhorn, other-register bank & 40 & 0.74 & $-0.013$ & 9\\
Inverted softmax, query-register bank & 40 & 0.73 & $-0.008$ & 14\\
Inverted softmax, other-register bank & 40 & 0.82 & $-0.018$ & 6\\
Whitening & 40 & 0.48 & $-0.066$ & 1\\
Hybrid with BM25 (raw tokens) & 40 & 3.65 & $-0.046$ & 9\\
Weighted mean, 0.7 on the expository rewrite & 40 & 0.87 & $+0.025$ & 40\\
\midrule
Online rewriter (sees only the personal query) & 24 & 0.81 & $+0.022$ & 23\\
Upper bound, same 24 pairs & 24 & 0.86 & $+0.022$ & 23\\
Mean of personal and online-rewrite vectors & 24 & 0.88 & $+0.029$ & 24\\
HyDE & 24 & 0.97 & $+0.038$ & 20\\
Mean of personal and HyDE vectors & 24 & 0.95 & $+0.057$ & 24\\
\bottomrule
\end{tabular}
\end{table}

CSLS removes the most hubs, but only when its reference queries share the register of the live queries; with references in the other register it removes fewer and costs more. In both forms it lowers nDCG, presumably because it also penalises documents that are relevant to many queries. Removing the register direction barely changes hubness.

The same holds for every bank-based correction we tried: mutual proximity, Sinkhorn normalisation and the inverted softmax all remove more hubs, and cost less, when their bank is in the live queries' register. With such a bank, mutual proximity and Sinkhorn remove slightly more hubs than CSLS (median ratios 0.66 and 0.65) at almost no cost (0.000 and $-0.002$ nDCG@10), but they do not recover the loss: they leave effectiveness where the mismatch put it. Feature-wise standardisation before mutual proximity \cite{nielsen2024hubness} does no better than mutual proximity alone (0.66, $+0.002$). A dual-bank variant, our approximation of DBSN \cite{pan2025dbsn} with a gallery bank of 1,000 documents, cost 0.04 with either bank. Whitening halves the skewness but costs 0.066. Projecting out the top 3 or 10 principal directions of the register differences does no better than one direction (ratios 0.96 and 0.99). Adding BM25 without stopword removal makes things worse: it suffers more from the mismatch (§\ref{a-lexical-retriever-is-affected-too}), and the hybrid is hubbier and loses 0.046.

\textbf{Size and origin of the bank.} The bank must also be large enough and come from the same collection (Table~\ref{tab:bank}). With 100 reference queries the three corrections keep most of their effect (median ratios 0.71--0.77), with 25 they lose most of it (0.83--0.95), and a bank of personal queries from another collection removes no hubs (0.97--1.18) and costs up to 0.031 nDCG@10 (CSLS). Smaller banks also cost as much effectiveness or more. A deployed system therefore needs a few hundred queries in its users' register, from its own collection, before a bank-based correction is worth using.

\textbf{Cost at query time.} The bank-based corrections compute each document's penalty once, from a bank $\times$ documents similarity matrix, and then subtract it from every score; at query time they cost one vector addition (CSLS, querybank normalisation) or a per-document Gaussian evaluation (mutual proximity), and the penalty must be recomputed when the index or the bank changes. The query-side rewriter of §\ref{aligning-the-registers} costs one call to a small LLM per query: latency, and less than \$0.10 per 1,000 queries at list prices.

\begin{table}[tb]
\caption{Bank-based corrections with banks of personal queries of different sizes, or from another collection, over the 40 pairs of the ten local models: median corrected/uncorrected skewness and mean nDCG@10 change. Source: \texttt{bank2.json}.}
\label{tab:bank}
\small
\begin{tabular}{@{}lcccccc@{}}
\toprule
& \multicolumn{2}{c}{CSLS} & \multicolumn{2}{c}{Mutual proximity} & \multicolumn{2}{c}{Sinkhorn} \\ \cmidrule(lr){2-3}\cmidrule(lr){4-5}\cmidrule(lr){6-7} Bank & Skew & $\Delta$nDCG & Skew & $\Delta$nDCG & Skew & $\Delta$nDCG\\
\midrule
full (reference half) & 0.69 & $-0.012$ & 0.66 & $0.000$ & 0.65 & $-0.002$\\
100 queries & 0.77 & $-0.012$ & 0.72 & $-0.003$ & 0.71 & $-0.005$\\
50 queries & 0.86 & $-0.012$ & 0.77 & $-0.005$ & 0.80 & $-0.009$\\
25 queries & 0.95 & $-0.018$ & 0.83 & $-0.012$ & 0.91 & $-0.016$\\
other collection & 1.18 & $-0.031$ & 0.97 & $-0.003$ & 1.10 & $-0.023$\\
\bottomrule
\end{tabular}
\end{table}

\subsection{Aligning the registers}\label{aligning-the-registers}

The \emph{upper bound} replaces the personal query by its expository rewrite, made from the original query in the same request as the documents' rewrites. Two remedies a deployed system could run see only the personal query, through one call to the same LLM (Appendix~\ref{app:prompts}): the \emph{online rewriter} rewrites it as a neutral, impersonal search query, and \emph{HyDE} \cite{gao2023hyde} writes a 60--120 word passage in the style of the collection, embedded on the document side. We also average the vector of the personal query with that of its rewrite or its HyDE passage. These were run with the eight small and API models on the three BEIR collections (24 pairs).

The online rewriter does as well as the upper bound: it sees only the casual query, yet it lowers the median skewness ratio to 0.81 and improves nDCG in 23 of 24 pairs, as often as the upper bound. The online rewrite is cheap: Mistral Large 3 used about 110 input and 23 output tokens per query, under \$0.10 per 1,000 queries at list prices; we did not measure latency.

\textbf{Which rewriter, which index.} A rewriter from another vendor helps less (Table~\ref{tab:cross}): on the three BEIR collections with the ten local models (30 pairs), Mistral Large 3's online rewrite gains $+0.009$ nDCG@10 (better in 23 pairs) against $+0.022$ (28) for Haiku's, and averaged with the personal query $+0.020$ against $+0.029$ (30 of 30 each). This is not because Haiku also wrote the documents: against an index written by Mistral Large 3, Haiku's online rewrite again gains more ($+0.039$, better in 29 of 30 pairs) than Mistral's ($+0.024$, 24 of 30). The rewriter matters, a shared generator does not. Both rewriters gain more against the Mistral-written index, where the uncorrected personal queries lose more to begin with.

\begin{table}[tb]
\caption{Online rewriter $\times$ index generator, three BEIR collections and ten local models (30 pairs): gain over the uncorrected personal query. Source: \texttt{review4.json}.}
\label{tab:cross}
\small
\begin{tabular}{@{}llccc@{}}
\toprule
Index written by & Online rewriter & $\Delta$nDCG@10 & Better & Skew ratio\\
\midrule
Haiku & Haiku & $+0.022$ & 28/30 & 0.82\\
 & Mistral & $+0.009$ & 23/30 & 0.88\\
Mistral & Haiku & $+0.039$ & 29/30 & 0.88\\
 & Mistral & $+0.024$ & 24/30 & 0.89\\
\bottomrule
\end{tabular}
\end{table}

\textbf{HyDE and query mixes.} HyDE improves effectiveness more but reduces hubs less. To separate HyDE's register effect from its general effect, we ran both LLM steps on the expository queries too (21 pairs). HyDE written from expository queries gains +0.044 over the uncorrected personal queries, close to the +0.039 of HyDE written from the personal ones: HyDE erases most of the register difference, and its gain beyond the upper bound (+0.022) is a general effect of query expansion rather than a register effect. Averaging the query's own vector with its rewrite or HyDE passage improves every pair. Weighting the mean towards the rewrite helps a little: a weight of 0.7 on the expository rewrite gains $+0.025$ in all 40 pairs, against $+0.024$ for equal weights and $+0.010$ for the weight of 0.15 used by AnchorQE \cite{sun2026anchorqe}. In practice this costs one short LLM call per query, or nothing if the index is written in the register its users write in.

\subsection{Re-ranking}\label{re-ranking}

A cross-encoder (ms-marco-MiniLM-L-6-v2) that re-scores the top 100 narrows the gap but does not close it (Table~\ref{tab:rerank}). With e5-small and bge-large as first stage on the four collections, the nDCG@10 cost of personal queries falls from 0.027 to 0.008 on average, and remains in 7 of 8 pairs. Re-ranking removes most of e5-small's hubs (NFCorpus: the most-retrieved document drops from 34 \% to 12 \% of result lists), but after bge-large it lowers nDCG@10 for both registers by 0.03--0.06, so it is a remedy only where the re-ranker is stronger than the first stage.

\begin{table}[tb]
\caption{Cross-encoder re-ranking (ms-marco-MiniLM-L-6-v2, top 100) after two first-stage models: nDCG@10 of expository (E) and personal (P) queries against expository documents, and the share (\%) of personal queries' result lists that contain the most-retrieved document. Source: \texttt{rerank.json}.}
\label{tab:rerank}
\small
\begin{tabular}{@{}llcccccc@{}}
\toprule
& & \multicolumn{2}{c}{Dense} & \multicolumn{2}{c}{Re-ranked} & \multicolumn{2}{c}{Top, P (\%)} \\ \cmidrule(lr){3-4}\cmidrule(lr){5-6}\cmidrule(lr){7-8} Collection & First stage & E & P & E & P & dense & re-ranked\\
\midrule
SciFact & e5-small & 0.662 & 0.611 & 0.692 & 0.672 & 8 & 2\\
SciFact & bge-large & 0.744 & 0.730 & 0.691 & 0.679 & 2 & 2\\
NFCorpus & e5-small & 0.295 & 0.274 & 0.338 & 0.334 & 34 & 12\\
NFCorpus & bge-large & 0.378 & 0.367 & 0.350 & 0.353 & 4 & 4\\
FiQA & e5-small & 0.559 & 0.504 & 0.593 & 0.584 & 9 & 4\\
FiQA & bge-large & 0.663 & 0.649 & 0.600 & 0.591 & 3 & 4\\
LoTTE & e5-small & 0.775 & 0.732 & 0.811 & 0.803 & 12 & 3\\
LoTTE & bge-large & 0.853 & 0.853 & 0.812 & 0.808 & 3 & 4\\
\bottomrule
\end{tabular}
\end{table}

\subsection{Summary and practical guidance}\label{summary-and-practical-guidance}

\textbf{Result.} Score corrections treat the symptom. The best of them, mutual proximity or Sinkhorn normalisation with a bank of queries in the users' register, remove about a third of the skewness at no cost, but recover none of the lost effectiveness, and every correction does worse with a bank in the index's register, a small bank or a bank from another collection. Aligning the registers treats the cause: averaging the query vector with a rewrite in the documents' register gains $+0.020$ to $+0.029$ nDCG@10 and helps in every pair, and one call to a small LLM that sees only the user's query is enough, though a rewriter from another vendor gains less. Re-ranking helps only where the re-ranker is stronger than the first stage, and adding BM25 makes things worse.

\textbf{Practical guidance.} For a system that writes its own index text, the results suggest four checks. (1) Measure the register gap of the embedder on the index: rewrite a few hundred documents into the users' register and compute the length of the mean difference; a large gap is a warning sign for hubs (§\ref{how-far-the-gap-predicts-the-cost}). (2) Monitor the share of result lists that contain the most-retrieved document, on real or simulated user queries rather than on queries written like the index: on NFCorpus under mismatch it reached 35 \% (e5-small) and 17 \% (e5-large), against 8 \% and 4 \% for expository queries. (3) If a hubness correction is used, calibrate it on a few hundred queries in the users' register and from the same collection; calibrated on the index's register it removes fewer hubs and costs more (Table~\ref{tab:remedies}). Mutual proximity or Sinkhorn normalisation then removes hubs at almost no cost; CSLS costs more. (4) Prefer aligning the registers to correcting the scores: rewrite the query with a small LLM and average its vector with the original query, or generate the index in the register the users write in. With BM25, remove stopwords: without that, the queries' casual words create extreme hubs.

\section{Case study: matching people to literary characters}\label{case-study-matching-people-to-literary-characters}

The effect is strongest in the application where we first met it. \anon[A public demonstration (name withheld for review)]{\emph{Elective Affinities} is a public demonstration} that matches a visitor's own writing (a message, a note, a few paragraphs) to 4,319 characters from 632 novels, mostly French. Each character is described by an LLM in two channels, embedded with multilingual-e5-small: 8 \textbf{facets}, third-person fragments of a critic's portrait (``a provincial notary, ambitious and anxious\ldots{}''), and 20 \textbf{echoes}, first-person sentences the character could plausibly write. Visitors write mostly in the first person. The application is thus an instance of the configuration studied above, an index written by an LLM in a formal register searched with personal queries, in another language and at a larger register distance.

\textbf{Severity.} On 33 real texts, without correction, the most-shown character (Marowsko, the minor pharmacist of Maupassant's \emph{Pierre et Jean}) appeared in 30 \% of result lists. On 400 simulated first-person users the most-shown character reached 43 \% of lists, and 90 characters (2 \%) filled 80 \% of all result slots.

\textbf{Register, not channel.} First-person queries against the third-person facets give severe hubs (most-shown character in 30 \% of lists on real texts, 65 \% on first-person mixtures), and so do third-person portrait queries against the first-person echoes (42 \%). Matched registers are mild (8.7 \% and 12.5 \%). Here the reverse mismatch also hurts, unlike in §\ref{the-mismatch-is-directional}, probably because the echoes are short, formulaic sentences. Hub counts follow closeness to the query centroid (ρ 0.35 and 0.47; the 20 strongest hubs sit at the 97th and 92nd percentiles) and not to the document centroid (ρ ≈ 0). Projecting out the register direction makes the worst hub worse, from 69 \% to 80--84 \% of lists.

\textbf{What worked.} CSLS plus per-character standardisation, calibrated on first-person queries, brought the most-shown character down to 1.5 \% of lists and raised known-item recall@10 from 12 \% to 35 \% over the previous static prior. A blind LLM judge (Claude Opus 5.5, 0--10 scale, 33 real texts) rated the corrected results 2.45 against 2.29 (better on 10 texts, worse on 1, p = 0.04). Re-ranking the top 40 with a small LLM (Claude Haiku 5.5) raised the score to 3.73 and improved every text; re-ranking 120 candidates gave 4.01, with half of the chosen characters coming from beyond rank 40, at a median added latency of 4.5 s.

The case study is the extreme of the controlled experiment: the embedder with the largest register gap, documents written by an LLM in a critic's register, and queries in the most personal register there is. It differs from the controlled setting in one respect: there are no relevance judgements, only a known-item test and a judge.

\section{Discussion}\label{discussion}

\textbf{A choice made at indexing time.} The register of an index is usually inherited from a prompt written for another purpose: a summary should be concise, a profile neutral, a description informative. Our results show that this choice is also a retrieval parameter. With most embedders the cost of a formal index against casual queries is modest on average, 0.01--0.02 nDCG@10, but it concentrates on the most casual users and on a few documents that fill many result lists. With some embedders, here the e5 family, it is large, and it grows with the collection. Large instruction-tuned embedders remove most of the controlled effect, which makes the choice of embedder one remedy among others, at a higher cost per query. An index generated by an LLM can be generated in more than one register at little extra cost, and the register can be chosen by the same evaluation that chooses the embedder. A third place to act is training: since the gap is a direction in the embedding space, contrastive training on paired rewrites of the same content in both registers, or a penalty on the offset $\Delta$, could reduce the mismatch without rewriting at query time. We have not tested this.

\textbf{Rewriting in sensitive settings.} A query rewriter changes what the user asked, and in medical, legal or financial search this needs to be visible. Because the rewrite is itself a short text, it can be logged, shown to the user and undone, and it can be checked against the original by the same fidelity tests we apply to the rewrites (§\ref{experimental-design}); a system can also keep both queries and merge their results. A lighter, fully auditable alternative is a bank-based correction calibrated on the users' queries, which removes hubs but, in our data, does not recover effectiveness.

\textbf{Hubness as a diagnostic.} Hubness is cheap to measure and needs no relevance judgements: the share of result lists that contain the most-retrieved document can be monitored on live traffic. Our results suggest using it as a diagnostic of a mismatch between the queries and the index, provided it is measured on queries in the users' register. Measured on queries written like the index, it shows little; this is the situation of offline evaluations that generate queries with the same LLM, in the same register, as the documents.

\textbf{Same gap, other modalities.} The query-centred hubs we observe are the text-only counterpart of the hubs of cross-modal retrieval, where queries and items also occupy different regions of a shared space \cite{liang2022modalitygap,bogolin2022qbnorm}. The first-order account of §\ref{a-first-order-account} applies to both: whenever the query distribution is offset from the item distribution, items that lie towards the queries receive a bonus from every query. This suggests that querybank methods work in cross-modal retrieval for the same reason they work here, and that they require the same care with the bank.

\textbf{Fairness between users.} Since the cost falls on the users who write most casually, register mismatch is also a question of fairness between users \cite{ekstrand2022fairness}. Users who write in the first person, at length and informally, are not a random subset of the population, and an index that serves them worse should be evaluated on their queries as well as on formal ones.

\section{Limitations and conclusion}\label{limitations-and-conclusion}

\textbf{Limitations.}

\begin{itemize}
\item
  Registers are produced by two LLMs, and the size of the effect depends on which (§\ref{a-second-rewriting-llm}): with the milder personal register of the second, the cost is clear only for the e5, MiniLM and gte models, and the reverse mismatch also adds hubs. The fidelity check finds content preserved, but the personal rewrites share stylistic habits that real users do not, and they are more casual than real queries (§\ref{where-real-queries-sit}). On LoTTE lifestyle, real queries confirm the effectiveness cost in every model and the hubness effect in most; in four other LoTTE domains the cost holds in 32 of 44 pairs and is a fifth to a half as large, and the hubness effect does not hold (§\ref{four-other-domains}). Personal queries also score below expository queries on personal documents in 27 of 44 pairs. The judges attribute their differences to added first-person framing rather than lost content, so part of the cost may come from that framing, which is itself a feature of casual queries.
\item
  One register pair (expository vs personal) and one language for the controlled experiment (English); the case study is in French. Other pairs, such as legal vs lay or technical vs marketing, remain to be tested.
\item
  Eleven embedders up to 560M parameters, with one commercial model, and two billion-parameter LLM-based embedders (gte-Qwen2-1.5B, Qwen3-Embedding-4B), which show the cost mainly with real queries; larger LLM-based embedders remain to be tested. The base models were evaluated only on 2,000-document subsamples, and the query-side remedies only with the eight smaller models.
\item
  The controlled grid uses collections of 3,000--5,000 documents. The scale test covers one collection (LoTTE, up to 119k answers) and six models: the cost of real casual queries persists at every size, but the hub effect of rewritten queries persists only for e5.
\item
  The query-side remedies use the same LLM that produced the expository documents. A rewriter from another vendor gains less than half as much, but against an index written by either LLM (§\ref{aligning-the-registers}), so this reflects the rewriter rather than a shared generator.
\item
  The case study's judged quality uses an LLM judge, not people. The human check of the rewrites covers 50 items rated by one author.
\item
  Single-vector dense retrievers, BM25, a simple hybrid and one cross-encoder only. Late-interaction retrievers such as ColBERT \cite{santhanam2022colbertv2} and learned sparse retrievers such as SPLADE remain to be tested, as do larger re-rankers. Our dual-bank Sinkhorn is an approximation of DBSN \cite{pan2025dbsn}, not the authors' implementation, and the further corrections exclude mistral-embed.
\item
  The first-order account (§\ref{a-first-order-account}) is a model of the scores, not a theorem about top-$k$ retrieval; it explains the location of the hubs and the role of the bank, but not the asymmetry between the two mismatches.
\end{itemize}

\textbf{Conclusion.} When people search an index written in a formal register, the documents that become hubs are those closest to where the queries lie, not to the centre of the corpus. These documents fill many result lists and push relevant ones out. Casual queries lose 0.01--0.04 nDCG@10 against formal documents, real forum questions lose more than search queries on the same answers at every collection size we tested and in five domains, by less where they are less casual (and with more hubs only on lifestyle), and the more personal the query, the larger the loss. Hubness reduction calibrated on the queries removes hubs but not the cost; aligning the registers, by rewriting the query or by writing the index in the users' register, removes both. Our controlled evidence covers English, one register pair written by two LLMs (the size of the effect depends on how casual the personal register is), single-vector encoder models up to 560M parameters, two LLM-based embedders of 1.5B and 4B parameters that are robust to the rewrites but not to real casual queries, and BM25, and collections up to 119k documents. Within that scope, systems that generate their own index text choose its register, and that choice should be evaluated like any other retrieval parameter. Contrastive fine-tuning on pairs of texts in the two registers, which the rewritten collections make possible, or a light query-side adapter trained on such pairs, might shrink the gap at its source without an LLM call per query. Code, prompts and the rewritten collections are released with the paper.

\textbf{Use of generative AI.} Claude (Anthropic) was used to write analysis code and to edit the text.

\appendix

\section{Every collection--model pair}\label{app:grid}

\begin{table}[tb]
\caption{Every collection--model pair: nDCG@10 and skewness of $N_{10}$ in the four conditions (query register $\to$ document register), and the paired-bootstrap 95\,\% interval of nDCG@10(P$\to$E) $-$ nDCG@10(E$\to$E). Source: \texttt{results\_*.json}, \texttt{bootstrap.json}.}
\label{tab:grid}
\scriptsize
\begin{tabular}{@{}llrrrrrrrrl@{}}
\toprule
& & \multicolumn{4}{c}{nDCG@10} & \multicolumn{4}{c}{Skewness of $N_{10}$} & \\ \cmidrule(lr){3-6}\cmidrule(lr){7-10} Model & Collection & E$\to$E & P$\to$E & P$\to$P & E$\to$P & E$\to$E & P$\to$E & P$\to$P & E$\to$P & $\Delta$nDCG 95\,\% CI\\
\midrule
e5-small & SciFact & 0.669 & 0.620 & 0.608 & 0.627 & 1.68 & 5.43 & 2.35 & 1.99 & [-0.081, -0.022]\\
 & NFCorpus & 0.293 & 0.278 & 0.296 & 0.304 & 6.31 & 32.67 & 8.38 & 3.07 & [-0.033, -0.010]\\
 & FiQA & 0.556 & 0.507 & 0.550 & 0.550 & 2.24 & 4.36 & 3.75 & 2.83 & [-0.073, -0.036]\\
 & LoTTE & 0.780 & 0.727 & 0.764 & 0.790 & 4.38 & 6.66 & 3.81 & 2.78 & [-0.060, -0.029]\\
\addlinespace[2pt]
e5-large & SciFact & 0.718 & 0.649 & 0.643 & 0.676 & 1.96 & 3.10 & 2.37 & 2.06 & [-0.092, -0.046]\\
 & NFCorpus & 0.344 & 0.317 & 0.350 & 0.355 & 2.51 & 12.63 & 19.97 & 4.16 & [-0.038, -0.016]\\
 & FiQA & 0.633 & 0.586 & 0.670 & 0.677 & 2.63 & 5.08 & 4.79 & 4.16 & [-0.062, -0.033]\\
 & LoTTE & 0.826 & 0.801 & 0.847 & 0.854 & 3.25 & 4.03 & 5.56 & 4.57 & [-0.037, -0.015]\\
\addlinespace[2pt]
bge-small & SciFact & 0.711 & 0.686 & 0.693 & 0.698 & 1.73 & 1.65 & 1.86 & 1.84 & [-0.042, -0.009]\\
 & NFCorpus & 0.336 & 0.318 & 0.313 & 0.335 & 2.17 & 3.70 & 7.06 & 2.37 & [-0.023, +0.002]\\
 & FiQA & 0.582 & 0.570 & 0.596 & 0.590 & 2.00 & 2.55 & 2.27 & 1.77 & [-0.021, +0.005]\\
 & LoTTE & 0.806 & 0.796 & 0.803 & 0.797 & 1.78 & 1.96 & 1.73 & 1.68 & [-0.016, +0.004]\\
\addlinespace[2pt]
bge-large & SciFact & 0.752 & 0.737 & 0.735 & 0.746 & 1.66 & 1.81 & 1.88 & 1.89 & [-0.028, -0.003]\\
 & NFCorpus & 0.378 & 0.367 & 0.373 & 0.369 & 1.67 & 2.63 & 2.34 & 2.26 & [-0.025, +0.001]\\
 & FiQA & 0.664 & 0.650 & 0.679 & 0.665 & 1.68 & 2.11 & 1.87 & 1.76 & [-0.028, -0.002]\\
 & LoTTE & 0.853 & 0.853 & 0.865 & 0.858 & 1.96 & 1.99 & 2.00 & 2.03 & [-0.009, +0.008]\\
\addlinespace[2pt]
gte-small & SciFact & 0.740 & 0.705 & 0.693 & 0.699 & 1.63 & 2.04 & 3.21 & 2.10 & [-0.044, -0.008]\\
 & NFCorpus & 0.350 & 0.331 & 0.333 & 0.356 & 3.14 & 5.30 & 4.35 & 2.15 & [-0.036, -0.009]\\
 & FiQA & 0.602 & 0.596 & 0.600 & 0.601 & 1.88 & 1.75 & 2.04 & 1.88 & [-0.021, +0.003]\\
 & LoTTE & 0.824 & 0.818 & 0.831 & 0.830 & 1.36 & 1.48 & 1.64 & 1.37 & [-0.013, +0.007]\\
\addlinespace[2pt]
MiniLM & SciFact & 0.688 & 0.649 & 0.653 & 0.657 & 1.66 & 1.78 & 1.71 & 1.63 & [-0.064, -0.020]\\
 & NFCorpus & 0.324 & 0.304 & 0.299 & 0.315 & 2.25 & 2.25 & 2.33 & 2.23 & [-0.025, -0.006]\\
 & FiQA & 0.600 & 0.579 & 0.600 & 0.599 & 1.72 & 2.19 & 2.06 & 1.69 & [-0.044, -0.012]\\
 & LoTTE & 0.824 & 0.823 & 0.827 & 0.821 & 1.49 & 1.30 & 1.44 & 1.58 & [-0.009, +0.010]\\
\addlinespace[2pt]
arctic-s & SciFact & 0.712 & 0.684 & 0.678 & 0.688 & 1.69 & 1.97 & 1.91 & 2.21 & [-0.056, -0.016]\\
 & NFCorpus & 0.315 & 0.307 & 0.307 & 0.316 & 3.59 & 3.72 & 3.60 & 5.71 & [-0.027, -0.003]\\
 & FiQA & 0.618 & 0.589 & 0.625 & 0.619 & 2.04 & 2.90 & 1.94 & 1.96 & [-0.041, -0.014]\\
 & LoTTE & 0.817 & 0.815 & 0.816 & 0.815 & 1.99 & 2.27 & 2.68 & 2.20 & [-0.014, +0.007]\\
\addlinespace[2pt]
jina-small & SciFact & 0.620 & 0.586 & 0.557 & 0.567 & 2.08 & 2.07 & 2.04 & 2.37 & [-0.052, -0.004]\\
 & NFCorpus & 0.289 & 0.268 & 0.280 & 0.295 & 8.19 & 7.57 & 12.58 & 9.19 & [-0.033, -0.009]\\
 & FiQA & 0.515 & 0.493 & 0.503 & 0.508 & 1.74 & 2.46 & 1.83 & 1.91 & [-0.040, -0.009]\\
 & LoTTE & 0.754 & 0.748 & 0.750 & 0.753 & 1.58 & 1.64 & 1.80 & 1.76 & [-0.016, +0.010]\\
\addlinespace[2pt]
nomic & SciFact & 0.706 & 0.686 & 0.685 & 0.704 & 1.79 & 1.81 & 1.78 & 1.79 & [-0.052, -0.015]\\
 & NFCorpus & 0.333 & 0.316 & 0.324 & 0.330 & 1.94 & 2.52 & 2.27 & 1.97 & [-0.028, -0.007]\\
 & FiQA & 0.595 & 0.576 & 0.603 & 0.598 & 1.93 & 2.11 & 2.14 & 2.12 & [-0.020, +0.006]\\
 & LoTTE & 0.822 & 0.827 & 0.827 & 0.821 & 1.60 & 1.57 & 1.51 & 1.78 & [-0.010, +0.007]\\
\addlinespace[2pt]
mxbai-large & SciFact & 0.752 & 0.739 & 0.738 & 0.741 & 1.51 & 1.67 & 1.56 & 1.63 & [-0.027, +0.001]\\
 & NFCorpus & 0.379 & 0.368 & 0.378 & 0.381 & 1.70 & 1.88 & 1.94 & 2.21 & [-0.024, +0.001]\\
 & FiQA & 0.676 & 0.660 & 0.673 & 0.663 & 1.94 & 2.43 & 1.82 & 1.81 & [-0.028, -0.003]\\
 & LoTTE & 0.857 & 0.857 & 0.865 & 0.858 & 1.71 & 1.69 & 1.74 & 1.84 & [-0.008, +0.008]\\
\addlinespace[2pt]
mistral-embed & SciFact & 0.776 & 0.762 & 0.755 & 0.768 & 1.57 & 1.94 & 1.76 & 1.56 & [-0.032, +0.003]\\
 & NFCorpus & 0.404 & 0.393 & 0.404 & 0.406 & 1.80 & 2.04 & 3.37 & 2.85 & [-0.023, +0.001]\\
 & FiQA & 0.719 & 0.733 & 0.769 & 0.758 & 2.54 & 2.77 & 2.42 & 2.17 & [+0.001, +0.026]\\
 & LoTTE & 0.890 & 0.895 & 0.912 & 0.906 & 1.84 & 1.98 & 2.56 & 1.88 & --\\
\bottomrule
\end{tabular}
\end{table}

\section{Real queries in five LoTTE domains}\label{app:domains}

\begin{table}[tb]
\caption{Real LoTTE queries in five domains, every model: nDCG@10 change of forum (F) and search (S) queries when the answers are rewritten expository. Source: \texttt{lotte\_domains.json}, \texttt{lotte\_natural.json}.}
\label{tab:domains-models}
\scriptsize
\begin{tabular}{@{}lcccccccccc@{}}
\toprule
& \multicolumn{2}{c}{Lifestyle} & \multicolumn{2}{c}{Writing} & \multicolumn{2}{c}{Recreation} & \multicolumn{2}{c}{Science} & \multicolumn{2}{c}{Technology}\\ \cmidrule(lr){2-3}\cmidrule(lr){4-5}\cmidrule(lr){6-7}\cmidrule(lr){8-9}\cmidrule(lr){10-11} Model & F & S & F & S & F & S & F & S & F & S\\
\midrule
e5-small & $-0.042$ & $-0.008$ & $-0.005$ & $-0.023$ & $-0.031$ & $-0.013$ & $-0.020$ & $-0.011$ & $-0.028$ & $-0.012$\\
e5-large & $-0.053$ & $-0.016$ & $-0.022$ & $-0.019$ & $-0.030$ & $-0.005$ & $-0.034$ & $-0.013$ & $-0.044$ & $-0.022$\\
bge-small & $-0.009$ & $-0.003$ & $-0.007$ & $-0.008$ & $-0.011$ & $-0.013$ & $+0.002$ & $-0.004$ & $-0.012$ & $-0.010$\\
bge-large & $-0.032$ & $-0.013$ & $-0.008$ & $+0.007$ & $-0.017$ & $-0.006$ & $0.000$ & $-0.001$ & $-0.023$ & $-0.020$\\
gte-small & $-0.022$ & $-0.004$ & $-0.005$ & $+0.004$ & $-0.012$ & $0.000$ & $-0.007$ & $-0.002$ & $-0.007$ & $-0.007$\\
MiniLM & $-0.015$ & $-0.002$ & $-0.006$ & $-0.001$ & $-0.009$ & $-0.012$ & $+0.001$ & $+0.004$ & $-0.010$ & $0.000$\\
arctic-s & $-0.011$ & $+0.003$ & $-0.007$ & $+0.009$ & $-0.021$ & $-0.006$ & $-0.005$ & $+0.003$ & $-0.014$ & $-0.012$\\
jina-small & $-0.012$ & $+0.004$ & $+0.004$ & $-0.002$ & $+0.010$ & $+0.002$ & $+0.002$ & $-0.005$ & $-0.008$ & $-0.010$\\
nomic & $-0.015$ & $+0.001$ & $+0.003$ & $+0.001$ & $-0.017$ & $+0.001$ & $-0.002$ & $+0.004$ & $0.000$ & $-0.003$\\
mxbai-large & $-0.027$ & $-0.004$ & $-0.002$ & $+0.010$ & $-0.009$ & $+0.002$ & $-0.007$ & $-0.002$ & $-0.010$ & $-0.008$\\
mistral-embed & $-0.022$ & $+0.003$ & $-0.008$ & $0.000$ & $-0.029$ & $-0.008$ & $-0.020$ & $-0.011$ & $-0.019$ & $-0.003$\\
\midrule
gte-Qwen2-1.5B & $-0.028$ & $-0.010$ & $-0.014$ & $-0.010$ & $-0.033$ & $-0.010$ & $-0.018$ & $-0.020$ & $-0.026$ & $-0.015$\\
Qwen3-Emb-4B & $-0.029$ & $-0.004$ & $-0.007$ & $-0.011$ & $-0.026$ & $-0.009$ & $-0.023$ & $-0.013$ & $-0.026$ & $-0.020$\\
\bottomrule
\end{tabular}
\end{table}

\section{Prompts}\label{app:prompts}

All prompts are in the released code; the rewriting and online prompts are reproduced here. \texttt{\{TEXT\}} is replaced by the document or query, and \texttt{\{DOCS\}} by a short description of the collection.

\textbf{Document rewriting} (Claude Haiku 5.5; the same prompt for Mistral Large 3):
\begin{quote}\small\ttfamily
Rewrite the text below twice, keeping its content exactly: every fact, finding, number, name and qualification, nothing added, nothing removed, similar length (within 20 \%).\\
1. "expository": third person, neutral and impersonal, as in an encyclopedia entry or a scientific abstract.\\
2. "personal": first person singular, everyday spoken style, as someone would write it in a message to a friend, a diary or a forum post ("I", "my", plain words, short sentences). The writer can be the person who did, read or lived what the text says, but do not invent any detail about them.\\
Answer with JSON only: \{"expository": "...", "personal": "..."\}\\
Text: <<< \{TEXT\} >>>
\end{quote}

\textbf{Query rewriting:}
\begin{quote}\small\ttfamily
The text below is a search query. Rewrite it twice as a search query with exactly the same content (same topic, same claim or question, nothing added):\\
1. "expository": a neutral, impersonal statement or question, as in a reference text.\\
2. "personal": first person, everyday spoken style, as someone would type it to a friend or on a forum ("I", "my"), without inventing any personal detail or new fact.\\
Keep both about as short as the original (at most twice its length). Answer with JSON only: \{"expository": "...", "personal": "..."\}\\
Query: <<< \{TEXT\} >>>
\end{quote}

\textbf{Online rewriter and HyDE} (sees only the personal query):
\begin{quote}\small\ttfamily
A user typed the search query below into a search engine over a collection of \{DOCS\}.\\
1. "online": rewrite the query as a neutral, impersonal search query, as it would be phrased in a reference text (third person, no "I" or "my", no chatty words). Keep exactly the same information need; add nothing; keep it short.\\
2. "hyde": write one short passage (60 to 120 words) in the style of the collection's documents that would answer the query. It may be imprecise; it is used only to search.\\
Answer with JSON only: \{"online": "...", "hyde": "..."\}\\
Query: <<< \{TEXT\} >>>
\end{quote}

\bibliographystyle{ACM-Reference-Format}
\bibliography{references}

@inproceedings{bogolin2022qbnorm,
  author = {Bogolin, Simion-Vlad and Croitoru, Ioana and Jin, Hailin and Liu, Yang and Albanie, Samuel},
  title = {Cross Modal Retrieval with Querybank Normalisation}, booktitle = {Proceedings of the IEEE/CVF Conference on Computer Vision and Pattern Recognition (CVPR)}, pages = {5194--5205}, year = {2022}}

@article{aucouturier2004sky,
  author = {Aucouturier, Jean-Julien and Pachet, Fran{\c{c}}ois},
  title = {Improving Timbre Similarity: How High is the Sky?},
  journal = {Journal of Negative Results in Speech and Audio Sciences}, volume = {1}, number = {1}, year = {2004}}

@phdthesis{berenzweig2007anchors,
  author = {Berenzweig, Adam}, title = {Anchors and Hubs in Audio-based Music Similarity},
  school = {Columbia University}, year = {2007}}

@inproceedings{conneau2018csls,
  author = {Lample, Guillaume and Conneau, Alexis and Ranzato, Marc'Aurelio and Denoyer, Ludovic and J{\'e}gou, Herv{\'e}},
  title = {Word Translation Without Parallel Data}, booktitle = {International Conference on Learning Representations (ICLR)}, year = {2018}}

@inproceedings{dinu2015hubness,
  author = {Dinu, Georgiana and Lazaridou, Angeliki and Baroni, Marco},
  title = {Improving Zero-Shot Learning by Mitigating the Hubness Problem}, booktitle = {International Conference on Learning Representations (ICLR), Workshop Track}, year = {2015}}

@article{feldbauer2019comparison,
  author = {Feldbauer, Roman and Flexer, Arthur},
  title = {A Comprehensive Empirical Comparison of Hubness Reduction in High-Dimensional Spaces},
  journal = {Knowledge and Information Systems}, volume = {59}, number = {1}, pages = {137--166}, year = {2019}, doi = {10.1007/s10115-018-1205-y}}

@inproceedings{gao2023hyde,
  author = {Gao, Luyu and Ma, Xueguang and Lin, Jimmy and Callan, Jamie},
  title = {Precise Zero-Shot Dense Retrieval without Relevance Labels}, booktitle = {Proceedings of the 61st Annual Meeting of the Association for Computational Linguistics (ACL)}, pages = {1762--1777}, year = {2023}}

@inproceedings{liang2022modalitygap,
  author = {Liang, Weixin and Zhang, Yuhui and Kwon, Yongchan and Yeung, Serena and Zou, James},
  title = {Mind the Gap: Understanding the Modality Gap in Multi-modal Contrastive Representation Learning},
  booktitle = {Advances in Neural Information Processing Systems (NeurIPS)}, volume = {35}, pages = {17612--17625}, year = {2022}}

@inproceedings{maia2018fiqa,
  author = {Maia, Macedo and Handschuh, Siegfried and Freitas, Andr{\'e} and Davis, Brian and McDermott, Ross and Zarrouk, Manel and Balahur, Alexandra},
  title = {{WWW'18} Open Challenge: Financial Opinion Mining and Question Answering},
  booktitle = {Companion Proceedings of The Web Conference 2018}, pages = {1941--1942}, year = {2018}}

@inproceedings{boteva2016nfcorpus,
  author = {Boteva, Vera and Gholipour Ghalandari, Demian and Sokolov, Artem and Riezler, Stefan},
  title = {A Full-Text Learning to Rank Dataset for Medical Information Retrieval}, booktitle = {Advances in Information Retrieval (ECIR)}, pages = {716--722}, year = {2016}}

@inproceedings{wadden2020scifact,
  author = {Wadden, David and Lin, Shanchuan and Lo, Kyle and Wang, Lucy Lu and van Zuylen, Madeleine and Cohan, Arman and Hajishirzi, Hannaneh},
  title = {Fact or Fiction: Verifying Scientific Claims},
  booktitle = {Proceedings of the 2020 Conference on Empirical Methods in Natural Language Processing (EMNLP)}, pages = {7534--7550}, year = {2020}}

@inproceedings{nielsen2024hubness,
  author = {Nielsen, Beatrix Miranda Ginn and Hansen, Lars Kai},
  title = {Hubness Reduction Improves Sentence-{BERT} Semantic Spaces},
  booktitle = {Proceedings of the 5th Northern Lights Deep Learning Conference (NLDL), PMLR 233}, pages = {181--204}, year = {2024}}

@misc{nogueira2019doc2query,
  author = {Nogueira, Rodrigo and Yang, Wei and Lin, Jimmy and Cho, Kyunghyun},
  title = {Document Expansion by Query Prediction}, howpublished = {arXiv:1904.08375}, year = {2019}}

@article{radovanovic2010hubs,
  author = {Radovanovi{\'c}, Milo{\v{s}} and Nanopoulos, Alexandros and Ivanovi{\'c}, Mirjana},
  title = {Hubs in Space: Popular Nearest Neighbors in High-Dimensional Data},
  journal = {Journal of Machine Learning Research}, volume = {11}, pages = {2487--2531}, year = {2010}}

@article{schnitzer2012scaling,
  author = {Schnitzer, Dominik and Flexer, Arthur and Schedl, Markus and Widmer, Gerhard},
  title = {Local and Global Scaling Reduce Hubs in Space},
  journal = {Journal of Machine Learning Research}, volume = {13}, pages = {2871--2902}, year = {2012}}

@inproceedings{sato2026modalitygap,
  author = {Sato, Shota and Kiyama, Hajime and Hirasawa, Tosho and Komachi, Mamoru},
  title = {When Modality Gap Reduction Fails: Prediction-Level Hubness in {CLIP}},
  booktitle = {Proceedings of the 2026 Conference on Empirical Methods in Natural Language Processing (EMNLP)}, pages = {23060--23083}, year = {2026}}

@inproceedings{chowdhury2024nnn,
  author = {Chowdhury, Neil and Wang, Franklin and Shenoy, Sumedh and Kiela, Douwe and Schwettmann, Sarah and Thrush, Tristan},
  title = {Nearest Neighbor Normalization Improves Multimodal Retrieval},
  booktitle = {Proceedings of the 2024 Conference on Empirical Methods in Natural Language Processing (EMNLP)}, pages = {22571--22582}, year = {2024}}

@misc{wang2024me5,
  author = {Wang, Liang and Yang, Nan and Huang, Xiaolong and Yang, Linjun and Majumder, Rangan and Wei, Furu}, title = {Multilingual {E5} Text Embeddings: A Technical Report},
  howpublished = {arXiv:2402.05672}, year = {2024}}

@inproceedings{xiao2023cpack,
  author = {Xiao, Shitao and Liu, Zheng and Zhang, Peitian and Muennighoff, Niklas and Lian, Defu and Nie, Jian-Yun},
  title = {{C-Pack}: Packed Resources For General {Chinese} Embeddings},
  booktitle = {Proceedings of the 47th International ACM SIGIR Conference on Research and Development in Information Retrieval (SIGIR)}, year = {2024}, doi = {10.1145/3626772.3657878}}

@misc{li2023gte,
  author = {Li, Zehan and Zhang, Xin and Zhang, Yanzhao and Long, Dingkun and Xie, Pengjun and Zhang, Meishan},
  title = {Towards General Text Embeddings with Multi-stage Contrastive Learning},
  howpublished = {arXiv:2308.03281}, year = {2023}}

@inproceedings{santhanam2022colbertv2,
  author = {Santhanam, Keshav and Khattab, Omar and Saad-Falcon, Jon and Potts, Christopher and Zaharia, Matei},
  title = {{ColBERTv2}: Effective and Efficient Retrieval via Lightweight Late Interaction},
  booktitle = {Proceedings of the 2022 Conference of the North American Chapter of the Association for Computational Linguistics (NAACL)}, pages = {3715--3734}, year = {2022}}

@inproceedings{khashabi2021gooaq,
  author = {Khashabi, Daniel and Ng, Amos and Khot, Tushar and Sabharwal, Ashish and Hajishirzi, Hannaneh and Callison-Burch, Chris},
  title = {{GooAQ}: Open Question Answering with Diverse Answer Types},
  booktitle = {Findings of the Association for Computational Linguistics: EMNLP 2021}, pages = {421--433}, year = {2021}}

@inproceedings{reimers2019sbert,
  author = {Reimers, Nils and Gurevych, Iryna},
  title = {Sentence-{BERT}: Sentence Embeddings using {Siamese} {BERT}-Networks},
  booktitle = {Proceedings of EMNLP-IJCNLP 2019}, pages = {3982--3992}, year = {2019}}

@misc{merrick2024arctic,
  author = {Merrick, Luke and Xu, Danmei and Nuti, Gaurav and Campos, Daniel},
  title = {{Arctic-Embed}: Scalable, Efficient, and Accurate Text Embedding Models},
  howpublished = {arXiv:2405.05374}, year = {2024}}

@misc{gunther2023jina,
  author = {G{\"u}nther, Michael and Ong, Jackmin and Mohr, Isabelle and Abdessalem, Alaeddine and Abel, Tanguy and Akram, Mohammad Kalim and Guzman, Susana and Mastrapas, Georgios and Sturua, Saba and Wang, Bo and Werk, Maximilian and Wang, Nan and Xiao, Han},
  title = {{Jina Embeddings 2}: 8192-Token General-Purpose Text Embeddings for Long Documents},
  howpublished = {arXiv:2310.19923}, year = {2023}}

@article{nussbaum2025nomic,
  author = {Nussbaum, Zach and Morris, John Xavier and Mulyar, Andriy and Duderstadt, Brandon},
  title = {{Nomic Embed}: Training a Reproducible Long Context Text Embedder},
  journal = {Transactions on Machine Learning Research}, year = {2025}, note = {arXiv:2402.01613}}

@inproceedings{bailey2016uqv100,
  author = {Bailey, Peter and Moffat, Alistair and Scholer, Falk and Thomas, Paul},
  title = {{UQV100}: A Test Collection with Query Variability}, booktitle = {Proceedings of the 39th International ACM SIGIR Conference on Research and Development in Information Retrieval}, pages = {725--728}, year = {2016}}

@inproceedings{wang2023query2doc,
  author = {Wang, Liang and Yang, Nan and Wei, Furu},
  title = {{Query2doc}: Query Expansion with Large Language Models}, booktitle = {Proceedings of the 2023 Conference on Empirical Methods in Natural Language Processing (EMNLP)}, pages = {9414--9423}, year = {2023}}

@article{aucouturier2008scalefree,
  author = {Aucouturier, Jean-Julien and Pachet, Fran{\c{c}}ois},
  title = {A Scale-Free Distribution of False Positives for a Large Class of Audio Similarity Measures},
  journal = {Pattern Recognition}, volume = {41}, number = {1}, pages = {272--284}, year = {2008}}

@misc{lee2024mxbai,
  author = {Lee, Sean and Shakir, Aamir and Koenig, Darius and Lipp, Julius},
  title = {Open Source Strikes Bread -- New Fluffy Embeddings Model},
  howpublished = {\url{https://www.mixedbread.ai/blog/mxbai-embed-large-v1}}, year = {2024}}

@inproceedings{smith2017invsoftmax,
  author = {Smith, Samuel L. and Turban, David H. P. and Hamblin, Steven and Hammerla, Nils Y.},
  title = {Offline Bilingual Word Vectors, Orthogonal Transformations and the Inverted Softmax}, booktitle = {International Conference on Learning Representations (ICLR)}, year = {2017}}

@inproceedings{wang2023balance,
  author = {Wang, Yimu and Jian, Xiangru and Xue, Bo},
  title = {Balance Act: Mitigating Hubness in Cross-Modal Retrieval with Query and Gallery Banks}, booktitle = {Proceedings of the 2023 Conference on Empirical Methods in Natural Language Processing (EMNLP)}, pages = {10542--10567}, year = {2023}, doi = {10.18653/v1/2023.emnlp-main.652}}

@inproceedings{pan2025dbsn,
  author = {Pan, Zhengxin and Wang, Haishuai and Wu, Fangyu and Zhang, Peng and Bu, Jiajun},
  title = {Hubness Reduction with Dual Bank Sinkhorn Normalization for Cross-Modal Retrieval}, booktitle = {Proceedings of the 33rd ACM International Conference on Multimedia (MM)}, year = {2025}, doi = {10.1145/3746027.3755468}}

@article{vake2025hype,
  author = {Vake, Domen and Vi{\v{c}}i{\v{c}}, Jernej and To{\v{s}}i{\'c}, Aleksandar},
  title = {Bridging the Question--Answer Gap in Retrieval-Augmented Generation: Hypothetical Prompt Embeddings}, journal = {IEEE Access}, volume = {13}, year = {2025}}

@misc{sun2026anchorqe,
  author = {Sun, Siyuan and Surdeanu, Mihai},
  title = {Query Expansion Is More Than Generation: Improving Dense Retrieval through Better Integration}, howpublished = {arXiv:2608.25521}, year = {2026}}

@inproceedings{dai2024sourcebias,
  author = {Dai, Sunhao and Zhou, Yuqi and Pang, Liang and Liu, Weihao and Hu, Xiaolin and Liu, Yong and Zhang, Xiao and Wang, Gang and Xu, Jun},
  title = {Neural Retrievers are Biased Towards {LLM}-Generated Content}, booktitle = {Proceedings of the 30th ACM SIGKDD Conference on Knowledge Discovery and Data Mining (KDD)}, year = {2024}, doi = {10.1145/3637528.3671882}}

@inproceedings{cao2025style,
  author = {Cao, Hongliu},
  title = {Writing Style Matters: An Examination of Bias and Fairness in Information Retrieval Systems}, booktitle = {Proceedings of the Eighteenth ACM International Conference on Web Search and Data Mining (WSDM)}, pages = {336--344}, year = {2025}, doi = {10.1145/3701551.3703514}}

@book{biber1988variation,
  author = {Biber, Douglas},
  title = {Variation across Speech and Writing},
  publisher = {Cambridge University Press},
  address = {Cambridge},
  year = {1988}
}

@book{biber2019register,
  author = {Biber, Douglas and Conrad, Susan},
  title = {Register, Genre, and Style},
  edition = {2},
  publisher = {Cambridge University Press},
  address = {Cambridge},
  year = {2019}
}

@inproceedings{penha2022variation,
  author = {Penha, Gustavo and C{\^a}mara, Arthur and Hauff, Claudia},
  title = {Evaluating the Robustness of Retrieval Pipelines with Query Variation Generators},
  booktitle = {Advances in Information Retrieval (ECIR)},
  year = {2022}
}

@inproceedings{zhuang2021typos,
  author = {Zhuang, Shengyao and Zuccon, Guido},
  title = {Dealing with Typos for {BERT}-based Passage Retrieval and Ranking},
  booktitle = {Proceedings of the 2021 Conference on Empirical Methods in Natural Language Processing (EMNLP)},
  year = {2021}
}

@article{ekstrand2022fairness,
  author = {Ekstrand, Michael D. and Das, Anubrata and Burke, Robin and Diaz, Fernando},
  title = {Fairness in Information Access Systems},
  journal = {Foundations and Trends in Information Retrieval},
  volume = {16},
  number = {1--2},
  pages = {1--177},
  year = {2022}
}

\end{document}